\documentclass[10pt,conference]{IEEEtran}
\IEEEoverridecommandlockouts

\usepackage{booktabs}
\usepackage{multirow}
\usepackage{graphicx}
\usepackage{xcolor}
\usepackage{balance}
\usepackage{enumitem}
\usepackage{url}
\usepackage{amsmath}
\usepackage{array}
\usepackage{colortbl}
\usepackage{tabularx}
\usepackage{mdframed}
\usepackage{listings}
\usepackage{tikz}
\usepackage{seqsplit}
\usetikzlibrary{shapes.geometric, arrows.meta, positioning}
\usepackage{microtype}          %
\usepackage[hidelinks]{hyperref}
\usepackage{cleveref}
\lstdefinestyle{pythonstyle}{
  language=Python,
  basicstyle=\ttfamily\scriptsize,
  keywordstyle=\bfseries,
  commentstyle=\itshape,
  breaklines=true,
  frame=single,
  xleftmargin=4pt,
  xrightmargin=4pt,
  aboveskip=4pt,
  belowskip=4pt,
  numbers=none,
  showstringspaces=false,
}
\usepackage{easy-todo}

\lstdefinestyle{diffstyle}{
  basicstyle=\ttfamily\scriptsize,
  breaklines=true,
  frame=single,
  xleftmargin=4pt,
  xrightmargin=4pt,
  aboveskip=4pt,
  belowskip=4pt,
  numbers=none,
  showstringspaces=false,
  keywords={public,private,protected,void,int,float,double,boolean,
             new,return,class,interface,extends,implements,static,final,
             abstract,super,this,null,true,false,if,else,for,while,do,
             try,catch,throw,throws,break,continue,import,package,
             fun,val,var,override,object,companion,data,sealed,open,when},
  keywordstyle=\color{blue!70!black}\bfseries,
  morestring=[b]",
  stringstyle=\color{green!50!black},
  moredelim=[l][\color{orange!70!black}]{@},
  moredelim=[l][\bfseries\color{teal!80!black}]{// (},
  moredelim=[l][\color{black!50}]{//     },
  literate=
    {+}{{{\color{teal}+}}}{1}
    {-}{{{\color{purple}-}}}{1},
}

\lstdefinestyle{compactrepair}{
  language=Java,
  basicstyle=\ttfamily\scriptsize,
  breaklines=true,
  breakatwhitespace=true,
  columns=fullflexible,
  keepspaces=true,
  frame=tb,
  rulecolor=\color{black!35},
  backgroundcolor=\color{gray!3},
  xleftmargin=0pt,
  xrightmargin=0pt,
  aboveskip=3pt,
  belowskip=3pt,
  numbers=none,
  showstringspaces=false,
  keywordstyle=\color{blue!65!black}\bfseries,
  commentstyle=\color{black!55}\itshape,
  stringstyle=\color{green!45!black},
  morekeywords={val,var,fun,override,when,is,as,object,companion,data,sealed},
  emph={WebView,WebViewClient,WebResourceRequest,Intent,KeyStore,Boolean,
        String,ActivityNotFoundException,Toast,Timber},
  emphstyle=\color{purple!65!black},
}

\mdfdefinestyle{findingbox}{%
  backgroundcolor=gray!5,
  linecolor=gray!50,
  linewidth=0.5pt,
  innerleftmargin=6pt,
  innerrightmargin=6pt,
  innertopmargin=6pt,
  innerbottommargin=6pt,
  skipabove=8pt,
  skipbelow=8pt
}

\newcommand{\numrepos}{387}
\newcommand{\numissues}{55,229}
\newcommand{\numcandidates}{2,838}
\newcommand{\numhybrid}{2,205}
\newcommand{\numdomains}{12}

\newcommand{\nummerges}{74}
\newcommand{\numreportedhigh}{164}

\newcommand{\numbulkapks}{2{,}346}
\begin{document}
\sloppy
\title{Still Vulnerable: Characterizing Recurring WebView Issues in Sensitive Android Domains}

\author{%
	\IEEEauthorblockN{Dimitrios Dafnis, Umma Soneyatul Jannat, Jyoti Prakash, Mikkel Baun Kj{\ae}rgaard, Abhishek Tiwari\textsuperscript{*}\thanks{\textsuperscript{*}Corresponding author.}}
	\IEEEauthorblockA{\textit{University of Southern Denmark}, Odense, Denmark\\
		\{didaf25, umjan25\}@student.sdu.dk, \{jyp, mbkj, abti\}@mmmi.sdu.dk}
}

\maketitle

\begin{abstract}
Hybrid Android apps combine native Android code with web content through WebView and related frameworks.  In sensitive domains, this boundary often carries authentication, sensitive data handling, and user-facing workflows, and when it fails, the consequences go beyond ordinary usability bugs.  Yet little is known about the hybrid-specific problems developers actually report and repair in practice.

This paper presents an empirical study of hybrid-app issues in open-source Android repositories across \numdomains{} sensitive domains. We manually confirm \numhybrid{} hybrid-specific issues from \numrepos{} repositories and inspect their reports, discussions, and closing artifacts.  The study identifies recurring failures in WebView callbacks, framework wrappers, URL and intent handling, JavaScript bridges, and security configuration, and shows how developers repair these failures in practice.  From these, we derive a set of recurring bug and fix patterns.  To examine the generalizability of the deduced patterns, we encode them into a lightweight tool, \textsc{HybridFixer}, and apply it to \numbulkapks{} hybrid apps from the F-Droid repository.  \textsc{HybridFixer} reported 695 issues across 362 apps.  To date, we have reported 164 of them, including the recommended repairs. The developers have accepted pull requests  for  \nummerges{} issues so far, indicating that the mined patterns capture recurring problems and mitigations in open-source Android apps.
\end{abstract}

\sloppy
\section{Introduction}\label{sec:intro}

Android hybrid applications (apps) combine native Android components with web technologies such as HTML, CSS, and JavaScript.  On Android, this combination is typically implemented through WebView-based APIs, which allow an app to load web resources, execute JavaScript code, and share selected Android objects with the JavaScript.  This programming model is attractive because it reduces redundant development effort and enables the reuse of existing web functionality.  However, bridging the Android and JavaScript worlds also creates a complex communication channel whose behavior depends on WebView configuration, callback ordering, URL dispatch, framework wrappers, and lifecycle state.

The problem is particularly important for sensitive-domain apps. Domains such as healthcare, banking, e-commerce, public services, security, and communication apps routinely process privacy-sensitive or security-critical data. In such apps, a hybrid-specific failure is not only a usability problem: a wrongly routed URL, a permissive SSL error handler, or an exposed JavaScript bridge may weaken authentication, leak sensitive data, or delegate security decisions to untrusted web content.  Therefore, understanding hybrid-app development issues is a necessary step toward building better empirical knowledge, program analyses, and developer support for this class of apps.

Existing research has analyzed hybrid Android apps mainly from the perspective of their attack surface.  Static and dynamic analyses have documented misconfigured WebView callbacks and broken SSL validation affecting millions of users~\cite{luo2011attacks,jin2014code,georgiev2012most,fahl2012eve,tiwari2020large}. Another line of work has studied information-flow leakage through JavaScript bridges~\cite{tiwari2023demand} and fingerprinting amplification in hybrid apps~\cite{tiwari2023fingerprinting}.  Domain-specific audits of mHealth and financial apps also report insecure storage and network communication practices~\cite{papageorgiou2018security,possemato2020https}. These studies are important, yet the picture that emerges is fragmented: each study exposes a specific vulnerability class, i.e., information flows or specific web vulnerabilities (e.g., code injection attacks). The closest work is the first empirical study of WebView-induced bugs by Hu et al.~\cite{hu2018twocities}. It characterized the root causes, consequences, and manifestations of 124 fixed bugs in 51 open-source apps; the major consequences were performance degradation, UI issues, and app crashes. Based on these findings, the authors built $\omega$\textsc{Droid}, a testing technique for bugs caused by misaligned WebView lifecycles. Despite these studies, some questions remain open. In particular, there is limited evidence on which WebView issues persist in sensitive-domain apps, where the boundary also governs authentication, payment, and URL-routing decisions, and how these issues differ across domains. Moreover, Hu et al.\ use patches to understand why bugs occur, leaving open whether repairs recur across projects and whether recurring repair patterns reveal similar issues in other apps. Throughout the paper, we use \emph{hybrid-specific issues} to refer to issues that arise at the WebView-based boundary between native Android code, web content, JavaScript bridges, and hybrid frameworks.

In this paper, we address these questions by studying hybrid-app development through GitHub issue reports and the patches that close them. Our three-stage empirical pipeline (Figure~\ref{fig:pipeline}) (i) first, mines Android hybrid apps across \numdomains{} sensitive domains and collects their issue histories, (ii) next,  manually validates which reports are truly hybrid-specific and inspects how they were repaired, and (iii) finally, derives recurring bug and fix patterns from the validated reports and their closing patches. To examine whether these patterns generalize beyond the original corpus, we implement \textsc{HybridFixer}, a lightweight checker, and apply it to an independent set of open-source apps from F-Droid~\cite{F-Droid}. \textsc{HybridFixer} reported 695 issues, and we reported \numreportedhigh{} manually validated issues to corresponding developers. At the time of writing the paper, pull requests for \nummerges{} issues have been accepted by the developers. This provides confidence that the patterns capture problems that recur across open-source Android apps. To relate these issues to current analyses, we also ran seven publicly available WebView analyzers on the developer-accepted cases. The static analyzers focus on bridge objects, information flow, and JavaScript vulnerabilities rather than the configuration and routing issues that make up most of the benchmark.  In contrast, the dynamic testers address runtime failures. Collectively, they identified two issues. This indicates a coverage gap for WebView boundary issues rather than a weakness of the analyzers within their own scopes. Our study is guided by five research questions:

\begin{description}[leftmargin=0.55cm,style=unboxed,itemsep=1pt]
\item[\textbf{RQ1}] \emph{How often do developers report hybrid-specific issues in sensitive-domain Android apps?}
\item[\textbf{RQ2}] \emph{What kinds of hybrid-specific issues are reported, and how do they differ across sensitive domains?}
\item[\textbf{RQ3}] \emph{How do developers repair these issues, and which repair patterns recur across projects?}
\item[\textbf{RQ4}] \emph{Do these patterns reveal similar problems in Android apps outside the mined repositories?}
\item[\textbf{RQ5}] \emph{Can existing WebView analyzers detect the maintainer-confirmed boundary issues that fall within their scope?}
\end{description}

\smallskip\noindent
In summary, this paper makes the following contributions:
\begin{enumerate}[leftmargin=*,itemsep=1pt]
  \item We provide a manually verified, multi-domain corpus of \numhybrid{} hybrid-specific Android issues from \numrepos{} open-source repositories in \numdomains{} sensitive domains.  The corpus links issue reports, domain labels, hybrid-issue categories, and closing artifacts, giving researchers and developers a concrete foundation for studying WebView-centered issues.
  \item We characterize how hybrid-app issues arise across the language boundaries, i.e., between Android and Web.  The study separates WebView callback failures, framework-wrapper defects, URL and intent-routing bugs, JavaScript-bridge failures, security misconfigurations, and user-experience problems, showing where framework-aware analysis is needed.
  \item We derive a three-tier set of fix patterns that connects recurring hybrid-app issues to concrete repair actions: 14~behavioral patterns, 8~UX patterns, and 7~security patterns backed by prior research and platform guidance. %
  \item We assess whether the mined patterns generalize beyond the study corpus using \textsc{HybridFixer}, a lightweight tool that encodes the derived bug and fix patterns. On 2,346 apps from the open-source app hosting platform F-Droid~\cite{F-Droid}, it reports 695 issues across 362 apps. We manually inspected and reported \numreportedhigh{} issues to the corresponding developers. At the time of writing, developers have accepted pull requests for \nummerges{}  issues, and others are under review.
\end{enumerate}

\section{Methodology}\label{sec:method}

\begin{figure}[t]
 \centering
 \begin{tikzpicture}[
   stage/.style={
     rectangle,
     rounded corners=3pt,
     draw=black!35,
     fill=gray!10,
     minimum width=1.05cm,
     minimum height=0.92cm,
     inner sep=4pt,
     font=\bfseries\scriptsize,
     align=center
   },
   detail/.style={
     rectangle,
     rounded corners=3pt,
     draw=black!30,
     fill=gray!5,
     text width=0.9\columnwidth,
     inner sep=6pt,
     font=\scriptsize,
     align=left
   },
   arr/.style={-Stealth, black!55, line width=0.8pt},
   node distance=0.38cm and 0.16cm
 ]

 \node[detail] (d1) {%
   \textbf{Collect issues from repositories}\hfill\textit{\color{black!55}Corpus}\\[1pt]
   \textcolor{black!55}{Search $\rightarrow$ filter $\rightarrow$ collect}\\[3pt]
   GitHub search; \numdomains{} sensitive domains; \numrepos{} repositories;
   \numissues{} screened issues
 };

 \node[detail, fill=blue!5, below=of d1] (d2) {%
   \textbf{Identify Hybrid-specific issues}\hfill\textit{\color{blue!60!black}RQ1--RQ2}\\[1pt]
   \textcolor{black!55}{Detect $\rightarrow$ verify and categorize}\\[3pt]
   \numcandidates{} candidates $\rightarrow$ \numhybrid{} confirmed issues;
   9 hybrid-issue categories
 };

 \node[detail, fill=teal!5, below=of d2] (d3) {%
   \textbf{Mine patterns \& validation}\hfill\textit{\color{teal!60!black}RQ3--RQ4}\\[1pt]
   \textcolor{black!55}{Mine $\rightarrow$ validate $\rightarrow$ generalize}\\[3pt]
   29 fix patterns;  164 issues reported, \nummerges{} accepted by developers
 };

 \draw[arr] (d1.south) -- (d2.north);
 \draw[arr] (d2.south) -- (d3.north);
 \end{tikzpicture}
\caption{Three-stage pipeline for studying hybrid-specific Android issues.}
\label{fig:pipeline}
\end{figure}
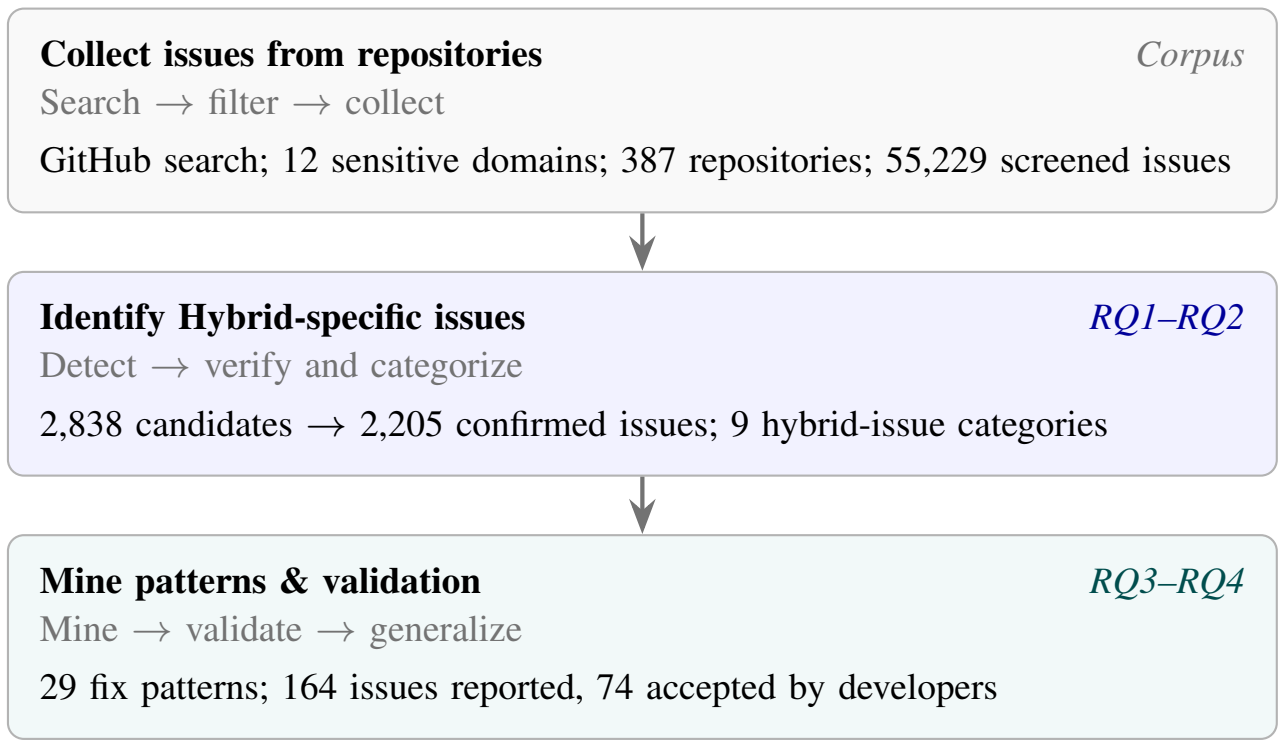

To answer the research questions, we follow the empirical pipeline shown in Figure~\ref{fig:pipeline}.  We start by collecting open-source Android hybrid apps from sensitive domains and their issue histories.  We then manually identify which reports are truly hybrid-specific and study how developers discuss and close them.  For closed issues, we inspect the corresponding fixes to understand which repair actions recur across projects, and we finally check whether these patterns also appear in hybrid apps outside our original corpus.

\subsection{Repository Search and Issue Collection}\label{sec:stage1}

We use the term \emph{domain} to refer to an application area, such as banking, healthcare, or communication. We selected \numdomains{} domains using two criteria: they are either subject to regulatory data-protection requirements or involve data whose unauthorized exposure can cause substantial harm. Google Play’s application category taxonomy~\cite{gplayCategories} guided our selection and naming of the domains. This selection covers domains commonly associated with sector-specific privacy or payment-data obligations, such as healthcare, banking, e-commerce, education, and public services, as well as other sensitive domains such as security tools, IoT and smart-home control, communication, news, social media, weather, and travel. These 12 domains define the scope of our study rather than an exhaustive list of sensitive applications.

We used GitHub search to identify Android repositories containing WebView-based functionality. We extracted the WebView search terms from the official Android documentation~\cite{androidWebViewApi}, covering the component itself (\texttt{WebView}), its event-handling clients (\texttt{WebViewClient}, \texttt{WebChromeClient}), navigation (\texttt{shouldOverrideUrlLoading}), and Java–JavaScript interaction (\texttt{addJavascriptInterface}, \texttt{@JavascriptInterface}, \texttt{evaluateJavascript}). Searching for the component and its clients allows repositories to be found through their WebView setup, regardless of which additional methods they call; the bridge-related terms also capture code connecting JavaScript to native Android functionality. 

We started with terms based on the domain names, such as \emph{health} for Healthcare and \emph{bank} for Banking. To find additional terms, two authors searched GitHub using the domain names and examined the descriptions and topics of the mobile app repositories they found. We reviewed the proposed terms together and retained those that named the application area or described a service provided by apps in that domain. For example, we included \emph{payment} as a keyword for Banking to capture repositories that describe payment services without explicitly using the term \emph{bank}.  All authors agreed on the final list of 28 keywords. %

Combining the seven WebView-based keywords with these and Java/Kotlin language filters produced \(7 \times 28 \times 2 = 392\) queries\footnote{All search queries, the keywords for each domain, and the search logs are provided in the supplementary materials and artifacts.}. For example, \texttt{addJavascriptInterface payment language:Java} combines a WebView bridge API with a Banking-related keyword and the Java language filter. We ran these queries against GitHub’s search/code and search/repositories endpoints and assigned each repository a provisional domain label from the query that surfaced it. This search yielded 10{,}336~unique candidate repositories.

Each repository is downloaded as a ZIP file and passed through an automated two-stage filter designed to select only genuine Android hybrid apps while excluding backend-only, iOS, and non-WebView projects. We treat a repository as backend-only when it contains neither an Android \texttt{Activity} nor a \texttt{View}-based interface. A repository is accepted as an Android project when its archive contains these canonical marker files: \texttt{AndroidManifest.xml}, and \texttt{build.gradle} or \texttt{build.gradle.kts}, and \texttt{settings.gradle}. 

Accepted repositories were then scanned at the source level using 17 literal substring patterns and 18 compiled regular expressions. We selected the literal strings from documented Android WebView class, API, and callback names~\cite{androiddevs_webview}, including \texttt{addJavascriptInterface}, \texttt{setJavaScriptEnabled}, and \texttt{\seqsplit{shouldOverrideUrlLoading}}. These strings provide fast, case-insensitive pre-filtering. We constructed the regular expressions to recognize Java/Kotlin code forms associated with WebView use, including WebView-typed declarations, WebViewClient subclasses, and \texttt{android.webkit} imports. Listing~\ref{lst:webview-filter} illustrates the expressions used to recognize WebView declarations, bridge calls, and imports. We ran the regular expressions only on source files that matched at least one literal. We retained a repository if at least one of those files matched a regular expression, yielding \numrepos{} confirmed Android hybrid app repositories.

\begingroup
\makeatletter
\let\originalListingCaption\lst@makecaption
\renewcommand{\lst@makecaption}[2]{%
	\originalListingCaption{#1}{#2}\par\vspace{6pt}%
}
\makeatother

\begin{lstlisting}[
	style=pythonstyle,
	float=t,
	captionpos=t,
	caption={WebView repository-filtering expressions (excerpt: 3 of 18).},
	label={lst:webview-filter}
	]
	WEBVIEW_REGEX_PATTERNS = [
	re.compile(r'\bWebView\b\s+\w+\s*='),
	re.compile(r'\.addJavascriptInterface\s*\('),
	re.compile(r'import\s+android\.webkit\.WebView'),]
\end{lstlisting}
\endgroup

For each of the \numrepos{} repositories, we collected all GitHub issues (both open and closed) via the GitHub REST API. This produced \numissues{} issues across all \numdomains{}~domains.

\subsection{Issue Screening and Manual Validation}\label{sec:stage2}

Identifying hybrid-specific issues among the reports collected in Section~\ref{sec:stage1} is not a simple keyword-matching task. The same terms that indicate a real WebView, JavaScript bridge, or framework defect may also appear in component lists, unrelated UI reports, or general platform discussions. We therefore first apply keyword matching to the titles and bodies of the collected issues to retrieve a broad set of candidates. We then manually inspect each candidate to decide whether it is truly hybrid-specific and whether the suggested categories are supported by the report, discussion, or closing artifacts.

Before running the keyword matching, we defined a provisional category taxonomy (Table~\ref{tab:categories}) from the Android WebView model~\cite{androiddevs_webview}. To construct it, four authors independently studied the official Android WebView documentation~\cite{androiddevs_webview,androidWebViewApi}. We then compared our findings and, through discussion, agreed on the nine categories and their representative signals shown in Table~\ref{tab:categories}. We grouped related functionality, such as WebView runtime behavior and callbacks under \emph{webview\_core}, API calls and settings under \emph{webview\_api}, and JavaScript interfaces under \emph{js\_bridge}. The documentation guided the API and callback signals, while framework names such as Cordova and Capacitor provided the framework-specific terms. The categories describe the WebView-related functionality or concern involved in an issue, including navigation, security, and user experience. During manual validation, we treat these categories as provisional labels and retain them only when the issue report, discussion, or closing patch supports them. To exemplify, \Cref{fig:category-examples} shows one representative closed-with-patch diff for each category.

\paragraph*{Keyword detection}

We use a keyword-based detection engine instead of a supervised classifier for two reasons. First, this stage is meant to retrieve candidate issues for manual review and labeling, not to make a fully automatic prediction. Second, to the best of our knowledge, there is no established labeled corpus of Android hybrid-app issues for training and evaluation. This choice also keeps the retrieval process transparent because each candidate is linked to the keyword rule that selected it. Prior work shows that noisy issue labels can distort mining results~\cite{herzig2013impact}; therefore, we use the engine only to generate candidates.

The engine comprises 75 compiled regular expression patterns organized into nine categories (Table~\ref{tab:categories}). We constructed these expressions from the categories' representative signals, including WebView API and callback names, hybrid-framework names, and issue-related phrases. We matched names directly and allowed spacing variations in phrases. For example, \verb|\baddJavascriptInterface\b| matches the API name, while \verb|\bweb\s*view\b| captures both ``WebView'' and ``web view''. Expressions such as \verb|\bwebview\s*white\s*screen\b| combine the component name with a problem description. All expressions are compiled for case-insensitive matching.

For each issue, the concatenated title and body are matched against every expression. An issue is flagged as a candidate hybrid issue when at least one expression matches; the matching categories are carried forward as provisional labels. Applied to the \numissues{} issues, the engine identifies \numcandidates{} candidates, all of which enter manual verification.

\paragraph*{Manual validation}

All \numcandidates{}~candidates are subjected to \emph{independent} manual review by four authors.  Each author examines the issue title, body, comments, referenced commits, and, when available, associated file changes without knowledge of the other authors' decisions.  Each candidate first receives one of two labels: \emph{Accept}---the issue describes a problem that is caused by or directly involves a WebView API, JavaScript bridge, or hybrid framework mechanism (e.g., missing \texttt{shouldOverrideUrlLoading}, Cordova plugin crash, broken \texttt{addJavascriptInterface} callback); or \emph{Reject}---hybrid-app terminology appears incidentally (e.g., ``WebView'' listed among affected components without describing a hybrid-specific defect).
For accepted issues, the provisional categories are also validated against the same evidence. 

We resolve disagreements through a reconciliation meeting. Each author explains the reason for their label, and a final decision is recorded only when all reviewers agree on the issue label and the retained categories. Before reconciliation, all four reviewers agreed on the Accept/Reject label for 86.6\% of the candidates; 10.7\% received a 3--1 decision, and 2.7\% were split 2--2. The mean pairwise Cohen's $\kappa$ across the six reviewer pairs was 0.80. All non-unanimous cases were discussed until consensus was reached. Of the \numcandidates{} candidates, \numhybrid{} were confirmed as hybrid-specific issues, while 633 were rejected as false positives. We assigned each confirmed issue to at least one of the nine categories.%
\begin{table}[t]
      \caption{Hybrid Issues Categories}
  \label{tab:categories}
  \begin{tabularx}{\columnwidth}{@{}lX@{}}
    \toprule
    \textbf{Category} & \textbf{Representative signals}\\
    \midrule
    \emph{webview\_core}             & WebView, WebViewClient, webkit\\
    \emph{hybrid\_framework}         & Cordova, Capacitor, Ionic, PhoneGap\\
    \emph{web\_native\_interaction}  & postMessage, onMessage, WebSocket, bridge messaging\\
    \emph{webview\_api}              & loadUrl, evaluateJavascript, WebSettings\\
    \emph{hybrid\_general}           & ``in-app browser'', cross-platform\\
    \emph{url\_handling}             & deep link, app link, intent URL\\
    \emph{webview\_security}         & XSS, CORS, SSL error, certificate\\
    \emph{webview\_ux}               & WebView scroll, zoom, progress bar\\
    \emph{js\_bridge}                & JavascriptInterface, addJavascriptInterface\\
    \bottomrule
  \end{tabularx}
\end{table}

\newcounter{categoryexample}
\newcommand{\catExampleLabel}[1]{\refstepcounter{categoryexample}\label{#1}\textbf{C\arabic{categoryexample}.}~}
\newcommand{\catExample}[1]{C\ref{#1}}
\newcommand{\catExampleRef}[1]{\catExample{#1} in Figure~\ref{fig:category-examples}}

\begin{figure*}[tp]
  \centering
  \scriptsize
  \renewcommand{\arraystretch}{1.12}
  \newcommand{\figrowsep}{\specialrule{0.25pt}{2pt}{2pt}}
  \setcounter{categoryexample}{0}
  \begin{tabularx}{0.98\textwidth}{@{}
    >{\raggedright\arraybackslash}p{0.20\textwidth}
    >{\raggedright\arraybackslash}p{0.34\textwidth}
    >{\raggedright\arraybackslash}X@{}}
    \toprule
    \textbf{Category / issue} & \textbf{Code signal in the closing patch} & \textbf{Description}\\
    \midrule
    \catExampleLabel{cat-ex:webview-core}\emph{webview\_core} -- WestHSApp~\#6 &
      \texttt{+ WebViewClient.onReceivedError(...)} &
      Direct change to core WebView/WebViewClient callback plumbing.\\
    \figrowsep
    \catExampleLabel{cat-ex:hybrid-framework}\emph{hybrid\_framework} -- capacitor-firebase~\#103 &
      \texttt{- cancel(id)} $\rightarrow$ \texttt{+ cancel(tag,id)} inside a Capacitor Firebase plugin &
      The edited code is framework glue between a JavaScript-facing Capacitor API and Android notification APIs.\\
    \figrowsep
    \catExampleLabel{cat-ex:web-native-interaction}\emph{web\_native\_interaction} -- home-assistant~\#5514 &
      \texttt{+ @JavascriptInterface handleBlob(data,...)} &
      Establishes a web-to-native message channel so WebView content can hand data to Android.\\
    \figrowsep
    \catExampleLabel{cat-ex:webview-api}\emph{webview\_api} -- ID.me SDK~\#6 &
      \texttt{+ getSettings().setJavaScriptEnabled(true)} &
      Uses a WebSettings API toggle that changes WebView behavior without changing bridge or routing logic.\\
    \figrowsep
    \catExampleLabel{cat-ex:hybrid-general}\emph{hybrid\_general} -- react-native-klarna~\#41 &
      \texttt{+ addJavascriptInterface(..., "AndroidResizeObserver")} and \texttt{+ onResize(...)} &
      Cross-platform integration glue: native WebView state is propagated to the React Native layer.\\
    \figrowsep
    \catExampleLabel{cat-ex:url-handling}\emph{url\_handling} -- FlowCrypt~\#1367 &
      \texttt{+ shouldOverrideUrlLoading(...)} with Chrome Custom Tabs dispatch &
      Decides where navigations are routed rather than how WebView renders or communicates.\\
    \figrowsep
    \catExampleLabel{cat-ex:webview-security}\emph{webview\_security} -- AgentWeb~\#1 &
      \texttt{- handler.proceed()} in \texttt{onReceivedSslError(...)} &
      Changes the WebView trust decision for invalid TLS certificates.\\
    \figrowsep
    \catExampleLabel{cat-ex:webview-ux}\emph{webview\_ux} -- Clicker~\#2311 &
      \texttt{+ onPageStarted(...)} / \texttt{+ onPageFinished(...)} update loading state &
      Connects WebView lifecycle events to host UI feedback rather than data flow or security policy.\\
    \figrowsep
    \catExampleLabel{cat-ex:js-bridge}\emph{js\_bridge} -- AlphaWallet~\#1944 &
      \texttt{+ @JavascriptInterface walletAddEthereumChain(...)} &
      Expands the JavaScript-exposed native bridge surface.\\
    \bottomrule
  \end{tabularx}
  \caption{Code samples from the nine detected categories. C1--C9 identify the row examples referenced in the text.}
  \label{fig:category-examples}
\end{figure*}
\subsection{Fix-Pattern Mining}\label{sec:stage3}

After identifying the hybrid-specific issues, we study how developers fix them. We use only closed issues with code-bearing artifacts, so each pattern is derived from the patch that resolved the issue. Of the \numhybrid{} validated issues, 1{,}682 (76.3\%) are closed. For each closed issue, we use the GitHub REST API to automatically identify linked pull requests and commits from its timeline and event records. We collect file diffs from the linked pull request or commit. When we identify both, we use the pull request. When neither a pull request nor a commit is linked, we look for comments in the issue discussion that reference a fixing commit and collect its diff. We include an issue in fix-pattern mining only if we can recover a file diff. Of the closed issues, 734 met this criterion. We excluded the remaining 948, including duplicates, stale reports, and issues closed with comments alone.

\paragraph*{Behavioral (token,~action) pattern mining}
We start with token--action pairs because many hybrid fixes are small changes around a recognizable WebView API call: a missing callback is added, an unsafe setting is removed, or a configuration value is changed.  This representation is simple enough to compare across projects while still preserving the repair action performed by the developer. For the behavioral pattern set, we look for the same token--action pair across projects. The token identifies the code element edited at the WebView boundary, e.g., \texttt{addJavascriptInterface} from \texttt{WebView}, \texttt{setJavaScriptEnabled} from \texttt{WebSettings}, the \texttt{onReceivedError} callback from \texttt{WebViewClient}, and the \texttt{@JavascriptInterface} annotation. The action records what the patch does, such as adding a callback,
removing a call, or setting a configuration value. For example, when a patch adds \texttt{setJavaScriptEnabled(true)}, we record \texttt{setJavaScriptEnabled} as the token and \emph{added and set to true} as the action.

We automatically extract candidate token--action pairs from the patches for the 734 issues. We use regular expressions to match WebView-related tokens on the added and removed lines of each file's diff. We skip imports and package declarations and filter out changes limited to comments or whitespace. For each file, we record a token as added if it appears only on added lines, and as removed if it appears only on removed lines. When a setter's Boolean argument is a literal, we include it in the action. If the same call appears on both sides of the diff with different Boolean literals, we record the value on the added line. For example, changing \texttt{setAllowFileAccess} from \texttt{true} to \texttt{false} yields \emph{set false}~(P10).

\subsubsection*{Pattern Identification and Curation}

We group edits with the same token and action and rank the resulting pairs by the number of distinct repositories and closing pull requests or commits in which they appear. Each pull request or commit counts once per pair, even if the edit appears several times in the patch. Four authors independently review all candidate pairs, starting with the highest-ranked. They check whether each matched edit changes a WebView API use, callback, or related host-side control path as part of the fix for the linked issue, and whether edits across patches implement the same repair. For example, the addition of \texttt{shouldOverrideUrlLoading} in \catExampleRef{cat-ex:url-handling} contributes to P03 because the callback routes links through Chrome Custom Tabs. We exclude incidental API matches, changes limited to comments or formatting, and WebView edits unrelated to the linked fix, such as unrelated changes bundled into a release patch. The authors resolve disagreements and finalize the labels in a reconciliation meeting.  

We retain a candidate as a separate pattern when it represents a clear, distinct repair for a verified hybrid-specific issue, even when the repair occurs in fewer projects. When multiple candidates represent the same repair, we group them under one pattern and combine their supporting evidence. This process yields \textbf{14~behavioral fix patterns (P01--P14)} (\Cref{tab:rq4:taxonomy}).
\begin{table}[t]
	\caption{Behavioural Fix Patterns}
	\label{tab:rq4:taxonomy}
	\centering\small
	\begin{tabularx}{\columnwidth}{@{}r>{\raggedright\arraybackslash}Xl@{}}
		\toprule
		\textbf{ID} & \textbf{Pattern (token / action)} & \textbf{Category}
		\\
		\midrule
		P01 & \textsf{addJavascriptInterface} / added & js\_bridge\\
		P02 & \texttt{@JavascriptInterface} / added & js\_bridge\\
		P03 & \textsf{shouldOverrideUrlLoading} / added & url\_handling\\
		P04 & \textsf{shouldInterceptRequest} / added & webview\_api\\
		P05 & \textsf{setJavaScriptEnabled} / added \& set true & webview\_api\\
		P06 & \textsf{evaluateJavascript} / added & js\_bridge\\
		P07 & \textsf{onReceivedError} / added & webview\_core\\
		P08 & \textsf{onPageFinished} / added & webview\_ux\\
		P09 & \textsf{clearCache} / added & webview\_api\\
		P10 & \textsf{setAllowFileAccess} (and companions) / set false & webview\_api\\
		P11 & \textsf{onReceivedSslError} / cancel-or-strip-proceed & webview\_security\\
		P12 & custom URL dispatcher (refinement of P03) & url\_handling\\
		P13 & \textsf{Handler.postDelayed} replaced by lifecycle coroutine & webview\_core\\
		P14 & \textsf{AndroidCAStore} loaded so user CAs are honored & webview\_security\\
		\bottomrule
	\end{tabularx}
\end{table}

\paragraph*{Behavioral Fix Patterns}
The first repair family (P01, P02, P05, P06) restores the web--native execution path. \textbf{P01} registers a JavaScript bridge with \textsf{addJavascriptInterface}; \textbf{P02} annotates the bridge methods that JavaScript is allowed to call; \textbf{P05} enables JavaScript execution when the WebView depends on it; and \textbf{P06} replaces the older \textsf{webView.loadUrl("javascript:")} idiom with \textsf{evaluateJavascript}.  These are not large updates.  They are missing pieces of the boundary between the rendered page and the host app.  When one of these is missing, the WebView may load normally, but the app-level workflow fails: a payment page cannot resize, a download handler is unreachable, or a web page cannot call the native operation it expects.

The second family (P03, P04, P07, P08) gives the Android host a place to make decisions about WebView navigation and page state.  \textbf{P03} adds \textsf{shouldOverrideUrlLoading}, allowing the app to decide whether a URL stays inside the WebView or is delegated to Android.  \textbf{P04} adds \textsf{shouldInterceptRequest} for host-controlled sub-resource loading. \textbf{P07} adds \textsf{onReceivedError}, turning silent blank-page failures into errors the app can log or present to the user. \textbf{P08} adds \textsf{onPageFinished}.  Although P08 appears in only three repositories, it accounts for 69 added occurrences, because the same callback is repeatedly used as scaffolding for post-load work such as JavaScript injection, loading-indicator dismissal, and host-state updates.  This is a useful distinction: repository support indicates that a repair recurs across projects, whereas within-patch repetition indicates that some callbacks become local infrastructure once a project adopts them.

The remaining behavioural (P09--P14) patterns are less uniform, but they capture important boundary conditions.  \textbf{P09} clears WebView cache during logout or account-switch flows, preventing stale HTML, JavaScript, or session state from crossing user boundaries.  \textbf{P10} locks down permissive WebSettings file/content access, and \textbf{P11} cancels invalid TLS certificates rather than proceeding through the error handler~\cite{androidDocs,fahl2012eve,georgiev2012most}. \textbf{P12} refines URL dispatch by moving some routing decisions into an app-level dispatcher before a WebView is created.  \textbf{P13} replaces delayed handlers in WebView activities with lifecycle-aware scheduling, and \textbf{P14} loads Android's CA store when an app must honor user-installed certificates.  These patterns are not as broad as P01--P08, but they are exactly the kinds of repairs that matter in sensitive apps: they decide what state persists, what local files can be read, which certificates are trusted, and whether delayed callbacks are cancelled when the WebView screen is closed.

\paragraph*{UX patterns}

UX fixes are different from token--action behavioral patterns because they often involve several callbacks and host-Activity changes rather than a single action.  Thus, we run a separate pass over the \emph{webview\_ux} closing artifacts (196~fix files, 39~with a unified patch) and group recurring shapes such as \textsf{WebViewClient}/\textsf{WebChromeClient} callbacks to loading indicators, title updates, download handling, or Activity lifecycle checks.  This yields \textbf{8~UX patterns} (U01--U08) summarised in \Cref{tab:rq4-ux:taxonomy}. 

The UX patterns show a different side of WebView repair.  Many WebView bugs are reported as loading, download, title, inset, or lifecycle problems, and the fix often spans several callbacks and host-Activity changes rather than one API token.  U01 connects page-load callbacks to loading indicators.  U02 lifts non-HTML downloads out of the WebView. U03 adds lifecycle guards around callbacks that touch host UI.  U04--U08 cover external-Intent fallback, host-title synchronization, edge-to-edge inset handling, stale override deletion, and scroll wiring for collapsing app bars.  These patterns are important because they show that a hybrid issue may be technically rooted in WebView but experienced by users as a broken Android screen.

\begin{table}[t]
	\caption{WebView UX repair patterns.}
	\label{tab:rq4-ux:taxonomy}
	\centering\small
	\begin{tabularx}{\linewidth}{@{}r>{\raggedright\arraybackslash}X@{}}
		\toprule
		\textbf{ID} & \textbf{Pattern (category / intent)}\\
		\midrule
		U01 & Wiring loading indicator to WebView page-load events\\
		U02 & Lifting non-HTML downloads out of the WebView\\
		U03 & Defensive lifecycle guards around WebView callbacks\\
		U04 & External-Intent fallback when in-app start fails\\
		U05 & Driving host-Activity title from loaded URL / page title\\
		U06 & Edge-to-edge / system-insets reconciliation around WebView\\
		U07 & Removing stale \textsf{shouldOverrideUrlLoading} override\\
		U08 & \textsf{setOnScrollChangeListener}-driven collapsing app bars\\
		\bottomrule
	\end{tabularx}
\end{table}

\paragraph*{Security Related Patterns}
Finally, we maintain a separate security tier for WebView misuse patterns that are well-documented outside the issue corpus. These patterns are included when prior Android or hybrid-app security studies, or Android's own security guidance, identify the API shape as a misuse and explain its security impact~\cite{androidNativeBridgeRisks,androidDocs,tiwari2020large,tiwari2023demand,tiwari2023fingerprinting}. This gives seven security-reference patterns (R01--R07), which we report separately from the behavioral and UX patterns in \Cref{tab:rq4-research:taxonomy}. For patterns with a clear CWE mapping~\cite{cwe}, \Cref{tab:rq4-research:taxonomy} reports the corresponding CWE ID.

\begin{table}[t]
  \caption{Security-reference WebView patterns}
  \label{tab:rq4-research:taxonomy}
  \centering\small
  \begin{tabularx}{\linewidth}{@{}r>{\raggedright\arraybackslash}Xl@{}}
    \toprule
    \textbf{ID} & \textbf{Pattern (token / shape)}
      & \textbf{CWE}\\
    \midrule
    R01 & \texttt{setMixedContentMode(\allowbreak MIXED\_CONTENT\_ALWAYS\_ALLOW)} & CWE-319\\
    R02 & \texttt{setWebContentsDebuggingEnabled\allowbreak (true)} without a debug-build guard & CWE-489\\
    R03 & JavaScript bridge exposes host-side dangerous sink & CWE-749\\
    R04 & Cleartext URL loaded into WebView (\texttt{loadUrl(\allowbreak"http://...")}) & CWE-319\\
    R05 & \texttt{setSafeBrowsingEnabled(false)} & ---\\
    R06 & Geolocation permission auto-granted without origin validation & CWE-346\\
    R07 & Sensitive host activity exposed to JavaScript as a bridge & CWE-749\\
    \bottomrule
  \end{tabularx}
\end{table}

R01--R03 and R07 are high-severity patterns: mixed-content mode that always allows cleartext subresources, WebView debugging enabled outside debug builds, JavaScript bridge methods that forward JS-controlled data to dangerous sinks, and a sensitive host Activity object exposed to JavaScript as a bridge.  R04--R06 cover cleartext WebView loads, disabled Safe Browsing, and geolocation permission auto-granting.  Together, the R-series complements the mined repairs with security shapes that may not often appear as ordinary GitHub issue closures but are well established as WebView risks.

\begin{table}[t]
	\caption{Behavioral detection patterns encoded in \textsc{HybridFixer}.
		B-numbers correspond to fix patterns P01--P14 in Table~\ref{tab:rq4:taxonomy}.}
	\label{tab:detection-patterns}
	\centering\small
	\newcommand{\detrowsep}{\specialrule{0.25pt}{1.6pt}{1.6pt}}
	\begin{tabularx}{\columnwidth}{@{}r>{\raggedright\arraybackslash}X@{}}
		\toprule
		\textbf{ID} & \textbf{Detection Signal}\\
		\midrule
		B01  & \textsf{addJavascriptInterface(} --- a native Android object is exposed to JavaScript running in the WebView\\
		\detrowsep
		B02  & bridge class has a public method without \texttt{@JavascriptInterface} --- not callable from JS on API~17+; all public methods reachable via reflection on older targets\\
		\detrowsep
		B03  & \textsf{shouldOverrideUrlLoading} absent from \texttt{WebViewClient} --- every URL loads inside the WebView\\
		\detrowsep
		B04  & \textsf{shouldInterceptRequest} absent --- sub-resource loading is not host-controlled\\
		\detrowsep
		B05  & \texttt{setJavaScriptEnabled(true)} --- JS execution enabled in the WebView\\
		\detrowsep
		B06  & \texttt{loadUrl("javascript:...")} ---  loadUrl with JavaScript result  should be replaced with \textsf{evaluateJavascript}\\
		\detrowsep
		B07  & \textsf{onReceivedError} absent from \texttt{WebViewClient} --- load failures produce a silent blank page\\
		\detrowsep
		B08  & \textsf{onPageFinished} absent --- no hook for post-load JS injection or loading-indicator dismissal\\
		\detrowsep
		B09  & \textsf{clearCache(} absent in logout or account-switch flow --- stale session state may persist\\
		\detrowsep
		\multirow{2}{*}{B10} & \textbf{B10a:} \texttt{setAllowFileAccess(true)} --- WebView can read \texttt{file://} URLs\\
		& \textbf{B10b:} \texttt{setAllowFileAccess\allowbreak{}FromFileURLs(true)} --- file-origin pages can issue cross-origin reads\\
		\detrowsep
		B11  & \textsf{onReceivedSslError} override calls \textsf{handler\allowbreak{}.proceed()} --- invalid TLS certificates silently accepted\\
		\detrowsep
		B12  & \textsf{Intent.ACTION\_VIEW} dispatcher absent --- off-origin URLs not delegated to the system browser\\
		\detrowsep
		B13  & \textsf{Handler.postDelayed} in WebView activity --- delayed callback retains a reference to the destroyed Activity\\
		\detrowsep
		B14  & \textsf{TrustManagerFactory.init(null)} --- user-installed CA certificates ignored\\
		\bottomrule
	\end{tabularx}
\end{table}

\subsection{Pattern-Based Validation with \textsc{HybridFixer}}\label{sec:validation}

Given the mined fix patterns, we derived 29 bug detection patterns:  14~behavioral matchers derived from P01--P14, with P10 represented by two closely related file-access checks, eight UX matchers derived from U01--U08, and seven security-reference matchers derived from R01--R07. \Cref{tab:detection-patterns} maps 14~behavioral detectors (denoted as B) derived from P01--P14\footnote{All other patterns are provided in the artifacts.}. We encoded these patterns in \textsc{HybridFixer}. Given an input app, \textsc{HybridFixer} reports WebView API uses, missing callbacks, bridge exposures, TLS and origin-handling misuses, and UX-related WebView omissions that match the pattern set. \textsc{HybridFixer} reports a fix (template-based) when it can infer a fix by just replacing the variables. Otherwise, it reports it for manual inspection.

\paragraph*{Implementation} \textsc{HybridFixer} integrates API matching with pattern-specific structural checks, implemented in Python using regular expressions. For instance, B07 examines explicit \textsf{WebViewClient} implementations for a missing \textsf{onReceivedError} override, but may report a false positive if the override is inherited. B09 identifies lexical logout or session-clearing indicators, such as \textsf{logout} or \textsf{signOut} methods, and flags a WebView file that contains such an indicator but no \textsf{clearCache} call. However, it may miss logout flows that lack these signals.

\section{Results}\label{sec:results}

We now present the results of our empirical analysis.  Across the validated issues, three trends stand out: hybrid-specific problems are concentrated in apps from a few sensitive domains, most reports concern WebView-core behavior or hybrid-framework integration, and many fixes repeat small changes around callbacks, bridge annotations, and routing. In the following, we present these results grouped by research question.

\subsection{RQ1: Frequency of Hybrid-Specific Issues}
\label{sec:rq1}

\begin{table}[tb]
	\caption{Hybrid Issues after Manual Validation.}
	\label{tab:rq1}
	\centering\small
	\setlength{\tabcolsep}{3.5pt}
	\begin{tabularx}{\columnwidth}{@{}>{\raggedright\arraybackslash}Xrrr@{}}
		\toprule
		\textbf{Domain} & \shortstack{\textbf{Total}\\\textbf{Issues}} &
		\shortstack{\textbf{Detected}\\\textbf{(Auto)}} &
		\shortstack{\textbf{Verified}\\\textbf{(Manual)}}\\
		\midrule
		Communication   & 15,451 & 1,153 & 1,035\\
		Security        & 15,491 &   720 &   444\\
		Banking         & 10,236 &   315 &   213\\
		Public Services & 5,631 &   213 &   182\\
		E-commerce      &    366 &   178 &   175\\
		IoT / Smart Home& 4,826 &   171 &   109\\
		News    &    219 &    26 &    24\\
		Education       &    952 &    22 &    11\\
		Weather         & 1,274 &    17 &     8\\
		Healthcare      &    382 &    13 &     3\\
		Travel / Booking&    291 &     4 &     1\\
		Social Media & 110 & 6 & 0\\
		\midrule
		\textbf{Total}  & \textbf{\numissues{}} & \textbf{\numcandidates{}} &
		\textbf{\numhybrid{}}\\
		\bottomrule
	\end{tabularx}
\end{table}

Table~\ref{tab:rq1} summarizes the number of issues after manual validation.  From \numcandidates{} automatically detected candidates, we confirm \numhybrid{} hybrid-specific issues across \numrepos{} repositories.  \emph{Communication} domain contains the largest number of verified issues (1{,}035), followed by \emph{Security} (444), \emph{Banking} (213), and \emph{Public Services} (182).  In other words, apps from the Communication and Security domains account for 1{,}479 issues, roughly two-thirds of the verified corpus.  For Communication, this concentration is consistent with the way many messaging applications are built: they often rely on hybrid frameworks such as Cordova, and Capacitor, so their issue trackers expose framework-level WebView problems rather than only raw Android WebView API failures.  Other domains have smaller numbers, but still contribute confirmed hybrid-specific issues across the corpus.

We also examine how often these verified issues were closed and how long the closures took.  Of the \numhybrid{} verified issues, 1{,}682 (76.3\%) are closed.  For each closed issue, we measure closing time as the interval between the issue creation and closing dates.  The median closing time is 8.6 days: nearly half of the closed issues were resolved within one week, while 8.1\% take more than a year.  The two largest domains differ in this respect.  Communication contributes the most issues but has a short median closing time (7.0~days), whereas Security has a longer median (25.9~days), consistent with issues that often involve URL routing, authentication, certificates, or configuration decisions. 

\begin{mdframed}[style=findingbox]
\textbf{Finding 1:} Manual validation confirms \numhybrid{} hybrid-specific issues from \numcandidates{} candidates across \numrepos{} repositories. Communication and Security apps account for 1{,}479 verified issues, roughly two-thirds of the corpus. 1{,}682 out of  \numhybrid{} were already closed, with a median closing time of 8.6~days, and 8.1\% remained open for more than a year.

\end{mdframed}

\subsection{RQ2: Categories of Hybrid-Specific Issues}
\label{sec:rq2}

RQ2 moves from frequency to the nature of the reported issues.  A hybrid issue is not a single kind of problem: it may involve the WebView runtime, a framework wrapper, URL routing, JavaScript bridges, or the communication between web content and native code.  We therefore code each verified issue by the layer of the hybrid stack involved and then compare those labels across domains.  This helps separate categories that are common across the corpus from categories that are tied to the way particular sensitive-domain apps use WebView.

\begin{figure*}
\centering
  \includegraphics[width=0.9\textwidth]{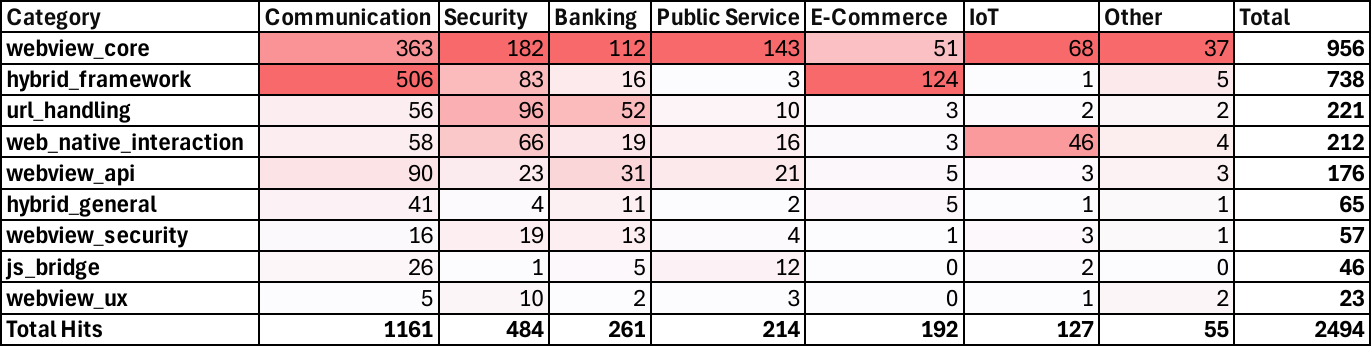}
      \caption{Category counts for verified hybrid issues across primary domains.}
  \label{tab:rq2}
\end{figure*}

\Cref{tab:rq2} depicts the assigned category labels.  Because one issue may involve more than one hybrid layer, the 2,205 verified issues yield 2,494 category instances.  The largest category is \emph{webview\_core}, covering 956 verified category instances related to WebView loading, callbacks, navigation, rendering, and error handling.  The second largest category is \emph{hybrid\_framework}, covering 738 instances in which developers reported the problem through Cordova, Capacitor, Ionic, or PhoneGap rather than directly through Android WebView APIs.

\Cref{tab:rq2} also shows the heat map for the distribution of these categories across domains. Communication accounts for 506 \emph{hybrid\_framework} instances, reflecting the use of Cordova InAppBrowser, Capacitor, and related wrappers in messaging apps; E-commerce accounts for 124 such instances, consistent with hybrid storefront and payment flows.  In contrast, Security and Banking both place \emph{url\_handling} second.  These reports involve the decisions around deep links, intent URLs, payment redirects, external authentication, and whether a URL should stay inside the WebView or be delegated to Android.  Public Services is concentrated around \emph{webview\_core}, while IoT is the clearest case where \emph{web\_native\_interaction} becomes prominent, matching the use of web-backed dashboards and device-control interfaces.  Thus, the category labels do more than count issue types; they show which part of the hybrid stack becomes fragile in each domain.

The \emph{hybrid\_framework} category is important because it changes where the developer observes the failure.  A report may mention an InAppBrowser, plugin, or framework wrapper even when the underlying problem is a WebView callback, setting, bridge, or navigation decision. This is why framework issues are especially visible in Communication and E-commerce, where many apps are built around cross-platform hybrid frameworks.

The explicit \emph{webview\_security} category is smaller (57 instances, 2.3\%), but security-relevant behavior also appears in other categories.  For example, URL routing and JavaScript bridges often carry security consequences even when the issue is reported as a functional failure.  Figure~\ref{fig:category-examples} illustrates this overlap: the SSL-error example (\catExampleRef{cat-ex:webview-security}) is a direct security defect, while the bridge example (\catExampleRef{cat-ex:js-bridge}) shows how annotation mistakes can disable Android-side functionality exposed to JavaScript.

The \emph{url\_handling} category is smaller in the aggregate (221 instances), but it is central in domains where WebView navigation carries application logic.  Security accounts for 96 such instances, Communication 56, and Banking 52.  These cover external links, custom schemes, payment redirects, off-origin loads, and intent URLs.  In these cases, the failure is not merely that a URL opens incorrectly; the host app must decide which navigation stays inside the WebView, which navigation is delegated to Android, and which navigation should be blocked. \catExampleRef{cat-ex:url-handling} shows this boundary: a security report is repaired through a \texttt{shouldOverrideUrlLoading} override.

\begin{mdframed}[style=findingbox]
\textbf{Finding 2:} The category distribution shows that hybrid-specific issues are shaped by the way each domain uses WebView.  WebView runtime behavior and hybrid-framework wrappers dominate overall, but Communication and E-commerce mostly expose wrapper-level problems, Security and Banking repeatedly involve URL routing and delegation, and IoT shows a stronger web--native interaction profile.  These results suggest that hybrid-specific issues surface differently across sensitive domains.
\end{mdframed}

\subsection{RQ3: Fix Patterns}
\label{sec:rq3}

\begin{figure}[t]
  \centering
  \includegraphics[width=\columnwidth]{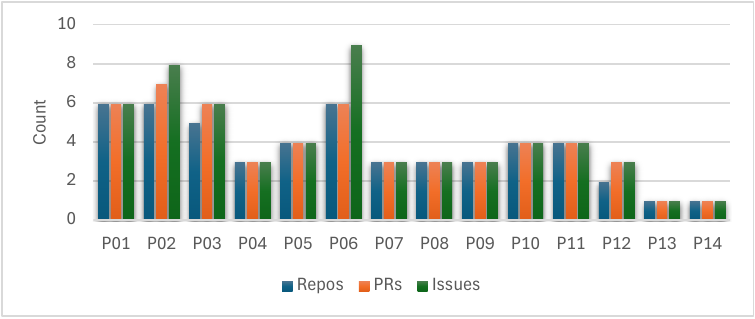}
    \caption{Distribution of the 14 behavioural WebView repair patterns
    (P01--P14)}
  \label{tab:rq4}
\end{figure}

Figure~\ref{tab:rq4} shows the distribution of the 14 behavioral WebView repair patterns (P01--P14).  \emph{Repos} presents the distinct repositories in which a pattern appears. \emph{PRs} counts the distinct closing pull requests or commits that contain the repair. \emph{Issues} presents the distinct verified closed issues linked to those repairs.  The most frequent patterns involve adding or adjusting  JavaScript interface object (\textbf{P01}), sharing of host methods via \texttt{@JavascriptInterface} (\textbf{P02}), and navigation callbacks (\textbf{P03}).  Mid-frequency patterns cover error and page-load handling, cache cleanup, and WebSettings restrictions, while the rarer patterns (P12--P14) address URL dispatch, lifecycle scheduling, and certificate-store behavior.  Taken together, the distribution confirms that the most common hybrid repairs are small but structurally important edits at the WebView boundary, and that security- or lifecycle-critical fixes recur even when they are individually infrequent.

\begin{figure}
  \centering
  \includegraphics[width=0.9\columnwidth]{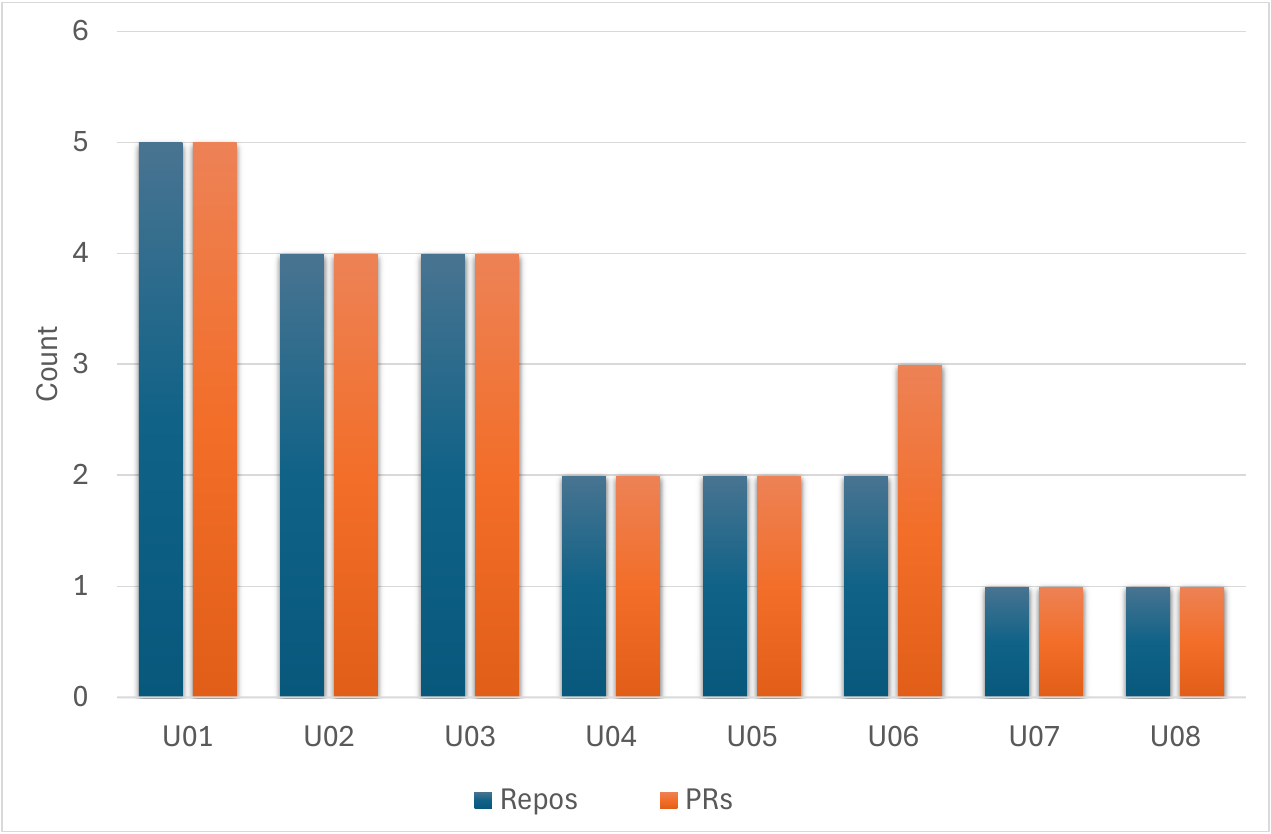}
    \caption{WebView UX repair patterns extracted from
    \emph{webview\_ux} closing artifacts.}
      \label{tab:rq4-ux}

\end{figure}

\Cref{tab:rq4-ux} shows the eight WebView UX repair patterns extracted
from \emph{webview\_ux} closing artifacts.  The three most frequent
patterns each appear in at least four repositories, while the remaining
five are observed in one or two repositories.  Together, these patterns
capture recurring ways in which WebView-based UX faults are diagnosed
and fixed in practice, ranging from layout and rendering adjustments to
navigation and lifecycle corrections.

\begin{mdframed}[style=findingbox]
\textbf{Finding 3:} Hybrid repairs are mostly small changes at the
WebView boundary.  The 14 behavioral patterns add or adjust JavaScript bridge
registration, JavaScript execution, navigation callbacks, error and page-load
handling, cache cleanup, WebSettings restrictions, TLS handling,
lifecycle scheduling, and certificate-store behavior.  The 8~UX
patterns show that many WebView faults are reported as broken Android
screens, while the 7~security-reference patterns capture established
WebView misuses.  These results show that many fixes are local, but
their impact can be security- or workflow-critical in sensitive apps.
\end{mdframed}

\subsection{RQ4: Recurring Issues}
\label{sec:rq4}

\begin{table}[t]
	\caption{Characteristics of the 362 apps with Detected Bugs}
	\label{tab:subjects}
	\centering\small
	\setlength{\tabcolsep}{4pt}
	\begin{tabular}{@{}lrrrr@{}}
		\toprule
		& \textbf{Size (kLOC)} & \textbf{Commits} & \textbf{Stars} & \textbf{Findings}\\
		\midrule
		Mean  & 126.1 & 2{,}348 & 895 & 2\\
		Max   & 4{,}166.1 & 39{,}360 & 38{,}573 & 7\\
		Min   & 0.2        & 2          & 0         & 1\\
		\midrule
		Total & 45{,}636.2 & 850{,}048 & 323{,}946 & 695\\
		\bottomrule
	\end{tabular}
\end{table}

To evaluate whether the mined bug and fix patterns expose problems in other apps, we applied \textsc{HybridFixer} on apps from the app hosting platform F-Droid. Of the 4,335 apps on F-Droid, 2,346 used WebView. Across these 2,346 apps, \textsc{HybridFixer} reported 695 issues across 362 apps. ~\Cref{tab:subjects} provides the characteristics of 362 apps and bug distribution. By detector family over the full \numbulkapks{}-APK run, behavioral matchers account for 481 issues, followed by security-related matchers (119), and UX matchers (95).

\begin{table}[t]
	\centering
	\caption{Issue Distribution Across Detection Patterns: detected (Det.), reported (Rep.), and accepted (Acc.) issues. In total, 695 issues were detected, 164 reported, and 74 accepted.}
	\label{tab:issue-distribution}
	\small\setlength{\tabcolsep}{5pt}
	\begin{tabular}{@{}lrrr@{\hspace{16pt}}lrrr@{}}
		\toprule
		\textbf{Pattern} & \textbf{Det.} & \textbf{Rep.} & \textbf{Acc.} & \textbf{Pattern} & \textbf{Det.} & \textbf{Rep.} & \textbf{Acc.}\\
		\midrule
		B03  & 133 & 27 & 12 & B11  & 47 & 6  & 1\\
		U04  & 95  & 58 & 26 & B10b & 44 & 16 & 6\\
		B06  & 88  & 15 & 8  & R01  & 33 & 7  & 3\\
		B10a & 76  & 22 & 8  & R07  & 29 & 3  & 3\\
		B09  & 76  & 2  & 2  & B13  & 12 & 2  & 2\\
		R02  & 57  & 5  & 2  & B14  & 5  & 1  & 1\\
		\bottomrule
	\end{tabular}
\end{table}

\Cref{tab:issue-distribution} shows the issue distribution across the detection patterns. Missing boundary handling appears most often, e.g., missing URL-loading overrides (B03) is the most widespread match. This is consistent with RQ3, i.e., many repairs in the issue corpus add a small callback, override, or routing hook around the WebView boundary. The top patterns also span permissive file access (B10a, B10b),  \textsf{loadUrl("javascript:...")} execution (B06), invalid TLS-certificate acceptance (B11), WebView debugging left enabled (R02), and UX external-intent fallback (U04).

To estimate the precision of HybridFixer and maximize the likelihood of timely maintainer feedback, we selected \numreportedhigh{} findings from repositories under active maintenance (i.e., repositories where developers were actively responding to issues). Next, two authors manually and independently inspected each bug before reporting it. The process included reviewing the code associated with the reported bug, analyzing the produced repair, matching it to the reported category, reproducing it where possible, and writing a detailed report for the developer. Two authors then compared their decisions in a reconciliation meeting, and all selected bugs were agreed to be valid and actionable. At the time of writing, maintainers have merged pull requests for \nummerges{} issues. Next, we present two case studies from the accepted pull requests. The remaining cases are available in the artifacts.

\paragraph*{Case study 1: Tiddloid editor WebView file access} Tiddloid lets users open and edit locally stored TiddlyWiki files inside a WebView.  Issue~\href{https://github.com/donmor/Tiddloid/issues/87}{donmor/Tiddloid\#87} matches \textbf{B10b}, which checks overly permissive file-origin access.  The app needs local file access because the wiki is loaded from device storage and may read its own local resources.  However, the editor also enabled \texttt{setAllowUniversalAccessFromFileURLs(true)}, which gives JavaScript running from a \texttt{file://} wiki page broader access than the app needs.  The accepted repair keeps the local file access required by TiddlyWiki, but removes the universal file-origin access flag.
\begin{lstlisting}[style=compactrepair]
wvs.setAllowFileAccess(true);
wvs.setAllowContentAccess(true);
wvs.setAllowFileAccessFromFileURLs(true);
- wvs.setAllowUniversalAccessFromFileURLs(true);
\end{lstlisting}

\paragraph*{Case study 2: OpenCloud Android privacy-policy routing}
OpenCloud Android uses a WebView to show its privacy policy.  Issue~\href{https://github.com/opencloud-eu/android/issues/164}{opencloud-eu/android\#164} matches \textbf{B03}
(\textsf{shouldOverrideUrlLoading} added).  The screen installed a \textsf{WebViewClient} only for load errors, leaving link routing to the default WebView behavior.  Ordinary \texttt{http(s)} links could still load, but non-web schemes such as \texttt{mailto:} did not leave the WebView for the mail app, and schemes such as \texttt{tel:}, \texttt{geo:}, \texttt{intent:}, or \texttt{market:} were not delegated to the Android app registered for that scheme.
The accepted repair adds the missing routing callback.  Web links remain inside the WebView, while non-web schemes are handed to Android with an \textsf{ActivityNotFoundException} guard.

\begin{lstlisting}[style=compactrepair]
override fun shouldOverrideUrlLoading(
    view: WebView?, request: WebResourceRequest?
): Boolean {
    val url = request?.url ?: return false
    val scheme = url.scheme?.lowercase()
    if (scheme == "http" || scheme == "https") return false
    return try {
        startActivity(Intent(Intent.ACTION_VIEW, url)
            .addFlags(Intent.FLAG_ACTIVITY_NEW_TASK))
        true
    } catch (e: ActivityNotFoundException) {
        false } }
\end{lstlisting}

\begin{mdframed}[style=findingbox]
\textbf{Finding 4:} Applying \textsc{HybridFixer} to \numbulkapks{} F-Droid hybrid apps yields 695 issues across 362 apps. To date, we reported \numreportedhigh{} issues. Maintainers have accepted \nummerges{} pull requests so far, suggesting that the discovered patterns capture recurring problems that remain relevant to both developers and researchers.
\end{mdframed}

\subsection{RQ5: Existing Analyzers on Maintainer-Confirmed Boundary Issues}

\begin{table}[t]
	\caption{Maintainer-confirmed issues by existing analyzers: \textsc{JSDroid} (JSD), \textsc{WebViewJSDetect} (WJD), Android Typecheck (TC), \textsc{BabelView} (BV), \textsc{IWanDroid} (IWD), $\omega$\textsc{Droid} ($\omega$D), and $\omega$\textsc{Test} ($\omega$T).}
	\label{tab:rq5-tools}
	\centering\footnotesize\setlength{\tabcolsep}{3pt}
	\begin{tabular}{@{}lccccccc@{}}
		\toprule
		& \textsc{JSD} & \textsc{WJD} & TC & \textsc{BV} & \textsc{IWD} & $\omega$\textsc{D} & $\omega$\textsc{T}\\
		\midrule
		Detected & 1 & 0 & 0 & 0 & 0 & 0 & 1\\
		\bottomrule
	\end{tabular}
\end{table}
To answer RQ5, we searched ACM DL and IEEE Xplore for combinations of \emph{Android}, \emph{hybrid app}/\emph{application}, \emph{WebView}, and \emph{static}/\emph{dynamic analysis}, followed by snowballing. We kept tools that are (1) publicly available, (2) can be compiled and run, and (3) whose documented scope corresponds to at least one class of hybrid-specific issues in our corpus. We excluded HybriDroid~\cite{hybridroid} because it could not be compiled (criterion 2); its repository has not been updated since 2019. Its targets remain covered: Android Typecheck finds more interoperation bugs than HybriDroid~\cite{bae2019interoperations}, and \textsc{IWanDroid} outperforms it on information flow~\cite{tiwari2023demand}. Seven analyzers remain: \textsc{WebViewJSDetect}~\cite{yuan2026webviewjsdetect}, \textsc{IWanDroid}~\cite{tiwari2023demand}, Android Typecheck~\cite{bae2019interoperations}, \textsc{BabelView}~\cite{rizzo2018babelview}, \textsc{JSDroid}~\cite{song2020javascript}, $\omega$\textsc{Droid}~\cite{hu2018twocities}, and  $\omega$\textsc{Test}~\cite{wTest}. Android Typecheck checks errors in the interaction between JavaScript and Java, while \textsc{IWanDroid} follows information flows across this language boundary. \textsc{BabelView} examines what an attacker could do through an exposed JavaScript bridge. \textsc{WebViewJSDetect} and \textsc{JSDroid} detect JavaScript and WebView security problems. $\omega$\textsc{Droid} and $\omega$\textsc{Test} test apps dynamically for runtime and lifecycle failures caused by the WebView. We ran all tools with their default configuration; the dynamic tools ran on an Android~10 x86 emulator with a one-hour budget per app.

We use the \nummerges{} issues whose pull requests were merged by the maintainers as the benchmark. Because \textsc{HybridFixer} found these issues, the benchmark contains only issues our patterns express and supports only a one-way comparison: it shows whether the analyzers detect these issues, not whether they detect issues that \textsc{HybridFixer} misses or how their recall compares. The benchmark also covers mainly WebView boundary issues: 71 of the \nummerges{} issues concern WebView configuration, URL routing, callbacks, script execution, or lifecycle handling (B03, B06, B09, B10a/b, B11, B13, B14, R01, R02, U04), and only 3 concern bridge objects (R07). For each tool, we identify the issues within its documented scope and run it on the app version before the accepted repair. We count an issue as detected only when the tool reports the same problem addressed by the merged patch; issues outside a tool's scope are not counted as missed.

Table~\ref{tab:rq5-tools} summarizes the results. The static analyzers target bridge objects, information flow, interoperation types, and JavaScript vulnerabilities; none of them checks WebView configuration or URL-routing decisions, which account for 45 of the \nummerges{} issues. \textsc{JSDroid} detects one of the three R07 bridge exposures. The dynamic testers target runtime failures, which include the crashes behind the 26 U04 issues. $\omega$\textsc{Test} detects one U04 issue among the 31 issues it could test;  for the remaining issues, its instrumentation failed on modern D8/R8 bytecode, the instrumented app crashed at launch, or the app did not install on the emulator. $\omega$\textsc{Droid} detected none. The undetected issues mainly involve project-specific WebView configuration, URL routing, lifecycle handling, and external-intent behavior. Conversely, the analyzers address problems our patterns do not cover, such as information flow across bridges, interoperation type errors, the impact of injected JavaScript, and runtime failures, so they complement rather than compete with \textsc{HybridFixer}.

\begin{mdframed}[style=findingbox]
\textbf{Finding 5:} Existing static analyzers do not target the WebView configuration and routing issues that make up most of our benchmark, and the dynamic testers, which target the runtime crashes behind U04 issues, detected one of them. In total, two of the \nummerges{} issues were detected, one R07 bridge exposure and one U04 issue. This indicates a coverage gap for WebView boundary issues, not a weakness of the analyzers on the bridge-object problems they target.
\end{mdframed}

\section{Discussion}\label{sec:discussion}

Across the five research questions, we observe a consistent pattern: many hybrid-specific issues appear at the boundary between Android and WebView, and developers usually repair them with small changes around that boundary.  The most common issue categories are \emph{webview\_core} and \emph{hybrid\_framework} (RQ2).  The behavioral fixes often add a missing callback, bridge annotation, routing decision, or lifecycle check (RQ3).  The same kinds of problems also appear in the independent F-Droid apps analyzed by \textsc{HybridFixer} (RQ4).  These results suggest that many hybrid-specific issues are not caused by rare or unusual failures.  They often arise because the Android side does not make the WebView boundary explicit enough.

This observation has direct implications for developers.  The derived patterns can be used as a practical review checklist: developers should check \texttt{WebViewClient} and \texttt{WebChromeClient} callbacks, JavaScript bridge annotations, URL and intent routing, TLS handling, and lifecycle-sensitive WebView code.  The domain-level results also show where this review should be focused.  Communication and E-commerce apps often expose framework-wrapper problems, Security and Banking apps repeatedly involve URL delegation, and IoT apps show more web--native interaction issues.

The results also show where current tools stop. Prior tools mainly focus on attack surface, information flow, or JavaScript/WebView security vulnerabilities, while many issues in our corpus involve boundary configuration, routing, UX behavior, and lifecycle handling (RQ5). Lightweight checks of these boundary decisions complement deeper bridge analyses rather than replace them. Issues that developers report through Cordova, Capacitor, or Ionic remain an open target for framework-aware analyses. The artifacts released with this work provide issue reports, validated labels, and closing patches that can support such analyses.

\section{Threats to Validity}\label{sec:threats}

\paragraph*{External validity}
Threats to external validity relate to the generalizability of our results.  Our study is based on open-source Android repositories hosted on GitHub and on F-Droid apps used for the validation study.  Therefore, our findings may not generalize to proprietary sensitive-domain apps, whose issue trackers, code review practices, and release processes are not visible.  To mitigate this threat, we do not restrict the study to a single app category or to a single framework.  We search across \numdomains{} sensitive domains, manually confirm \numrepos{} hybrid repositories, and validate the derived patterns on an independent
\numbulkapks{}-APK F-Droid set.  Still, the verified issue corpus is not uniformly distributed: Communication and Security contribute the largest shares of issues.  Thus, our results should be read as evidence about the studied open-source hybrid-app population, not as a claim that every sensitive domain fails with the same frequency.

\paragraph*{Internal validity}
Threats to internal validity concern our methodology and whether it can affect the reported results.  First, the issue-retrieval step is based on GitHub search and keyword rules.  Some real hybrid issues may use project-specific terminology and may not be retrieved, while some retrieved issues may mention WebView only incidentally.  To reduce this risk, we use the keyword engine only to collect candidate issues; the final \numhybrid{} issues are obtained after independent manual inspection by the four authors and reconciliation.  Second, assigning domains and issue categories requires human judgment.  Borderline apps or multi-purpose apps may fit more than one sensitive domain, and one issue may involve more than one hybrid layer.  We therefore use the domain labels for broad comparisons and report category overlaps instead of forcing each issue into a single category.  Third, our fix-pattern mining depends on visible patches.  If an issue is closed without a patch, fixed outside GitHub, or repaired through a project-specific change that does not touch an observable WebView API or callback, our mining may miss it.  Finally, the RQ4 repair campaign involves manual validation of sampled bugs.  To reduce bias, two authors manually and independently validated each case and used maintainer-merged pull requests only as external confirmation. %

\section{Related Work}\label{sec:related}

WebView has mostly been studied as an Android attack surface.  Luo et al.~\cite{luo2011attacks} showed how WebView APIs and JavaScript-to-Java interfaces weaken the sandbox inside apps, and Jin et al.~\cite{jin2014code} studied code injection through HTML5-based mobile apps.  Several studies have also reported recurring SSL and HTTPS problems in Android and hybrid apps~\cite{fahl2012eve,georgiev2012most,liu2018ssl,fahl2013rethinking,possemato2020https}. Other work studies Android permissions, inter-component communication, and source-code vulnerability detection~\cite{felt2011android,chin2011analyzing,senanayake2022android}. Sensitive-domain apps have also been studied, for example in mHealth data handling and HTTPS adoption~\cite{papageorgiou2018security,possemato2020https}, building on earlier large-scale Android security analysis~\cite{enck2011study}.  These studies are important, but they mainly focus on vulnerabilities, analysis techniques, or compiled apps. Our work instead studies the hybrid issues developers report and the patches that close them.

Repository mining is an established methodology for Android quality studies.  Prior work has linked fault-prone APIs to app quality and user ratings~\cite{linares2014api,bavota2015impact}.  Humbatova et al.~\cite{humbatova2020taxonomy} used GitHub and Stack Overflow artifacts to build a taxonomy of faults in deep-learning systems, and prior mining studies show why careful sampling and manual validation are needed~\cite{kalliamvakou2014promises,herzig2013impact}.  Our work uses
a similar empirical style, but studies hybrid Android issues in sensitive domains.  Our fix-pattern abstraction is related to prior work on mining recurring fixes~\cite{liu2018mining,liu2019tbar,koyuncu2020fixminer}; however, we use patterns to characterize how developers repair WebView-related issues, not to advance automated program repair.

The closest line of work studies hybrid apps directly.  Prior studies characterize hybrid apps by their Play Store presence, framework structure, and performance overhead~\cite{malavolta2015hybrid,heitkotter2013framework,biornhansen2020empirical}. Tiwari et al.~\cite{tiwari2020large} analyzed Android--web hybridization at scale, with follow-up work on fingerprinting and information-flow analysis~\cite{tiwari2023fingerprinting,tiwari2023demand}. Other tools target specific hybrid-app issues, including bridge interoperation errors~\cite{bae2019interoperations}, attacker-model bridge analysis~\cite{rizzo2018babelview}, and JavaScript and WebView security issues~\cite{song2020javascript,yuan2026webviewjsdetect}. Most closely related, Hu et al.~\cite{hu2018twocities} characterized WebView-induced bugs and built $\omega$\textsc{Droid}, which tests apps for lifecycle misalignment. Its successor, $\omega$\textsc{Test}~\cite{wTest}, extends this testing with WebView-oriented test generation. In contrast, our work focuses on sensitive domains, separates framework, URL routing, and security issues, and derives repair patterns that reveal similar issues in other apps. The two lines are complementary, i.e., the testers observe runtime behavior that static checks miss, whereas our checks target boundary decisions such as WebView configuration and URL routing.

\section{Conclusion}\label{sec:conclusion}

This paper presented an empirical study of hybrid-app development
issues in open-source Android apps from \numdomains{} sensitive
domains.  From \numcandidates{} candidates, we manually verified
\numhybrid{} hybrid-specific issues across \numrepos{} repositories and
studied how developers discuss, categorize, and repair them.  The results
show that hybrid issues are substantial but unevenly distributed:
apps in the Communication and Security domains account for roughly
two-thirds of the verified corpus, and the dominant issue categories are
\emph{webview\_core} and \emph{hybrid\_framework}.  By inspecting
patched closing artifacts, we derived 14~behavioral fix patterns,
8~UX patterns, and 7~security-reference patterns, showing that many
hybrid repairs add missing callbacks, annotations, routing logic, or
lifecycle guards around WebView behavior.  We then encoded these
patterns in \textsc{HybridFixer} and applied them to an independent
F-Droid corpus, where the tool reported 695 findings across
362~apps.  Maintainers merged \nummerges{} submitted pull requests,
providing external evidence that the mined patterns capture problems
developers recognize as real.  Overall, the study offers a manually
validated view of how hybrid Android apps failed and how developers repaired them in sensitive
domains.

\vspace{1em}
\noindent\fcolorbox{black!25}{black!2}{%
	\parbox{\dimexpr\columnwidth-2\fboxsep-2\fboxrule\relax}{%
		\textbf{Data Availability.} \textbf{Data Availability.} Our dataset and \textsc{HybridFixer} are available on Zenodo~\cite{dafnis2026artifacts}: \url{https://doi.org/10.5281/zenodo.25770927}.
	}%
}

\section*{Acknowledgment}
This work is funded by Digital Research Centre Denmark (DIREC), National Defence Technology Centre (NFC), and Danish Industry Foundation (project 2025-0766).

\balance
\bibliographystyle{IEEEtran}
\bibliography{references}

@article{tiwari2020large,
	title = {A Large Scale Analysis of Android — Web Hybridization},
	journal = {Journal of Systems and Software},
	volume = {170},
	pages = {110775},
	year = {2020},
	issn = {0164-1212},
	doi = {https://doi.org/10.1016/j.jss.2020.110775},
	url = {https://www.sciencedirect.com/science/article/pii/S0164121220301898},
	author = {Abhishek Tiwari and Jyoti Prakash and Sascha Groß and Christian Hammer}
}

@misc{dafnis2026artifacts,
	author       = {Dafnis, Dimitrios and Jannat, Umma Soneyatul and Prakash, Jyoti and Kj{\ae}rgaard, Mikkel Baun and Tiwari, Abhishek},
	title        = {Artifacts for the Paper: {Still Vulnerable: Characterizing Recurring WebView Issues in Sensitive Android Domains}},
	year         = {2026},
	howpublished = {Zenodo},
	doi          = {10.5281/zenodo.25770927},
	url          = {https://doi.org/10.5281/zenodo.25770927}
}

@misc{gplayCategories,
	author       = {{Google}},
	title        = {Choose a category and tags for your app or game},
	howpublished = {Play Console Help},
	year         = {2026},
	url          = {https://support.google.com/googleplay/android-developer/answer/9859673?hl=en-GB},
	note         = {Accessed: Nov. 3, 2026}
}

@inproceedings{hu2018twocities,
	author = {Hu, Jiajun and Wei, Lili and Liu, Yepang and Cheung, Shing-Chi and Huang, Huaxun},
	title = {A tale of two cities: how WebView induces bugs to Android applications},
	year = {2018},
	isbn = {9781450359375},
	publisher = {Association for Computing Machinery},
	address = {New York, NY, USA},
	url = {https://doi.org/10.1145/3238147.3238180},
	doi = {10.1145/3238147.3238180},
	booktitle = {Proceedings of the 33rd ACM/IEEE International Conference on Automated Software Engineering},
	pages = {702–713},
	numpages = {12},
	location = {Montpellier, France},
	series = {ASE '18}
}

@INPROCEEDINGS{bae2019interoperations,
	author={Bae, Sora and Lee, Sungho and Ryu, Sukyoung},
	booktitle={2019 IEEE/ACM 41st International Conference on Software Engineering (ICSE)}, 
	title={Towards Understanding and Reasoning About Android Interoperations}, 
	year={2019},
	volume={},
	number={},
	pages={223-233},
	doi={10.1109/ICSE.2019.00038}}

@InProceedings{rizzo2018babelview,
	author="Rizzo, Claudio
	and Cavallaro, Lorenzo
	and Kinder, Johannes",
	editor="Bailey, Michael
	and Holz, Thorsten
	and Stamatogiannakis, Manolis
	and Ioannidis, Sotiris",
	title="BabelView: Evaluating the Impact of Code Injection Attacks in Mobile Webviews",
	booktitle="Research in Attacks, Intrusions, and Defenses",
	year="2018",
	publisher="Springer International Publishing",
	address="Cham",
	pages="25--46",
	isbn="978-3-030-00470-5"
}

@article{yuan2026webviewjsdetect,
	title = {WebViewJSdetect: Javascript vulnerability detection in android webview via coverage-guided thread-adaptive concurrent abstract interpretation},
	journal = {Computer Networks},
	volume = {275},
	pages = {111908},
	year = {2026},
	issn = {1389-1286},
	doi = {https://doi.org/10.1016/j.comnet.2025.111908},
	url = {https://www.sciencedirect.com/science/article/pii/S1389128625008746},
	author = {Zhanhui Yuan and Zhi Yang and Jinglei Tan and Hongqi Zhang}
}

@ARTICLE{song2020javascript,
	author={Song, Wei and Huang, Qingqing and Huang, Jeff},
	journal={IEEE Transactions on Dependable and Secure Computing}, 
	title={Understanding JavaScript Vulnerabilities in Large Real-World Android Applications}, 
	year={2020},
	volume={17},
	number={5},
	pages={1063-1078},
	doi={10.1109/TDSC.2018.2845851}}

@INPROCEEDINGS{tiwari2023fingerprinting,
	author={Tiwari, Abhishek and Prakash, Jyoti and Rahimov, Alimerdan and Hammer, Christian},
	booktitle={2023 IEEE/ACM 10th International Conference on Mobile Software Engineering and Systems (MOBILESoft)}, 
	title={Understanding the Impact of Fingerprinting in Android Hybrid Apps}, 
	year={2023},
	volume={},
	number={},
	pages={28-39},
	doi={10.1109/MOBILSoft59058.2023.00011}}

@INPROCEEDINGS{tiwari2023demand,
	author={Tiwari, Abhishek and Prakash, Jyoti and Hammer, Christian},
	booktitle={2023 IEEE 34th International Symposium on Software Reliability Engineering (ISSRE)}, 
	title={Demand-driven Information Flow Analysis of WebView in Android Hybrid Apps}, 
	year={2023},
	volume={},
	number={},
	pages={415-426},
	doi={10.1109/ISSRE59848.2023.00020}}

@inproceedings{luo2011attacks,
	author = {Luo, Tongbo and Hao, Hao and Du, Wenliang and Wang, Yifei and Yin, Heng},
	title = {Attacks on WebView in the Android system},
	year = {2011},
	isbn = {9781450306720},
	publisher = {Association for Computing Machinery},
	address = {New York, NY, USA},
	url = {https://doi.org/10.1145/2076732.2076781},
	doi = {10.1145/2076732.2076781},
	booktitle = {Proceedings of the 27th Annual Computer Security Applications Conference},
	pages = {343–352},
	numpages = {10},
	location = {Orlando, Florida, USA},
	series = {ACSAC '11}
}

@inproceedings{jin2014code,
	author = {Jin, Xing and Hu, Xunchao and Ying, Kailiang and Du, Wenliang and Yin, Heng and Peri, Gautam Nagesh},
	title = {Code Injection Attacks on HTML5-based Mobile Apps: Characterization, Detection and Mitigation},
	year = {2014},
	isbn = {9781450329576},
	publisher = {Association for Computing Machinery},
	address = {New York, NY, USA},
	url = {https://doi.org/10.1145/2660267.2660275},
	doi = {10.1145/2660267.2660275},
	booktitle = {Proceedings of the 2014 ACM SIGSAC Conference on Computer and Communications Security},
	pages = {66–77},
	numpages = {12},
	location = {Scottsdale, Arizona, USA},
	series = {CCS '14}
}

@inproceedings{enck2011study,
	title = "A study of android application security",
	author = "William Enck and Damien Octeau and Patrick McDaniel and Swarat Chaudhuri",
	year = "2011",
	month = jan,
	day = "1",
	language = "English (US)",
	series = "Proceedings of the 20th USENIX Security Symposium",
	publisher = "USENIX Association",
	pages = "315--330",
	booktitle = "Proceedings of the 20th USENIX Security Symposium",
	note = "20th USENIX Security Symposium ; Conference date: 08-08-2011 Through 12-08-2011",
}

@inproceedings{fahl2012eve,
	author = {Fahl, Sascha and Harbach, Marian and Muders, Thomas and Baumg\"{a}rtner, Lars and Freisleben, Bernd and Smith, Matthew},
	title = {Why eve and mallory love android: an analysis of android SSL (in)security},
	year = {2012},
	isbn = {9781450316514},
	publisher = {Association for Computing Machinery},
	address = {New York, NY, USA},
	url = {https://doi.org/10.1145/2382196.2382205},
	doi = {10.1145/2382196.2382205},
	booktitle = {Proceedings of the 2012 ACM Conference on Computer and Communications Security},
	pages = {50–61},
	numpages = {12},
	location = {Raleigh, North Carolina, USA},
	series = {CCS '12}
}

@inproceedings{georgiev2012most,
	author = {Georgiev, Martin and Iyengar, Subodh and Jana, Suman and Anubhai, Rishita and Boneh, Dan and Shmatikov, Vitaly},
	title = {The most dangerous code in the world: validating SSL certificates in non-browser software},
	year = {2012},
	isbn = {9781450316514},
	publisher = {Association for Computing Machinery},
	address = {New York, NY, USA},
	url = {https://doi.org/10.1145/2382196.2382204},
	doi = {10.1145/2382196.2382204},
	booktitle = {Proceedings of the 2012 ACM Conference on Computer and Communications Security},
	pages = {38–49},
	numpages = {12},
	location = {Raleigh, North Carolina, USA},
	series = {CCS '12}
}

@inproceedings{felt2011android,
	author = {Felt, Adrienne Porter and Chin, Erika and Hanna, Steve and Song, Dawn and Wagner, David},
	title = {Android permissions demystified},
	year = {2011},
	isbn = {9781450309486},
	publisher = {Association for Computing Machinery},
	address = {New York, NY, USA},
	url = {https://doi.org/10.1145/2046707.2046779},
	doi = {10.1145/2046707.2046779},
	booktitle = {Proceedings of the 18th ACM Conference on Computer and Communications Security},
	pages = {627–638},
	numpages = {12},
	location = {Chicago, Illinois, USA},
	series = {CCS '11}
}

@inproceedings{chin2011analyzing,
	author = {Chin, Erika and Felt, Adrienne Porter and Greenwood, Kate and Wagner, David},
	title = {Analyzing inter-application communication in Android},
	year = {2011},
	isbn = {9781450306430},
	publisher = {Association for Computing Machinery},
	address = {New York, NY, USA},
	url = {https://doi.org/10.1145/1999995.2000018},
	doi = {10.1145/1999995.2000018},
	booktitle = {Proceedings of the 9th International Conference on Mobile Systems, Applications, and Services},
	pages = {239–252},
	numpages = {14},
	location = {Bethesda, Maryland, USA},
	series = {MobiSys '11}
}

@inproceedings{kalliamvakou2014promises,
	author = {Kalliamvakou, Eirini and Gousios, Georgios and Blincoe, Kelly and Singer, Leif and German, Daniel M. and Damian, Daniela},
	title = {The promises and perils of mining GitHub},
	year = {2014},
	isbn = {9781450328630},
	publisher = {Association for Computing Machinery},
	address = {New York, NY, USA},
	url = {https://doi.org/10.1145/2597073.2597074},
	doi = {10.1145/2597073.2597074},
	booktitle = {Proceedings of the 11th Working Conference on Mining Software Repositories},
	pages = {92–101},
	numpages = {10},
	location = {Hyderabad, India},
	series = {MSR 2014}
}

@INPROCEEDINGS{herzig2013impact,
	author={Herzig, Kim and Just, Sascha and Zeller, Andreas},
	booktitle={2013 35th International Conference on Software Engineering (ICSE)}, 
	title={It's not a bug, it's a feature: How misclassification impacts bug prediction}, 
	year={2013},
	volume={},
	number={},
	pages={392-401},
	doi={10.1109/ICSE.2013.6606585}}

@inproceedings{linares2014api,
	author = {Linares-V\'{a}squez, Mario and Bavota, Gabriele and Bernal-C\'{a}rdenas, Carlos and Di Penta, Massimiliano and Oliveto, Rocco and Poshyvanyk, Denys},
	title = {API change and fault proneness: a threat to the success of Android apps},
	year = {2013},
	isbn = {9781450322379},
	publisher = {Association for Computing Machinery},
	address = {New York, NY, USA},
	url = {https://doi.org/10.1145/2491411.2491428},
	doi = {10.1145/2491411.2491428},
	booktitle = {Proceedings of the 2013 9th Joint Meeting on Foundations of Software Engineering},
	pages = {477–487},
	numpages = {11},
	location = {Saint Petersburg, Russia},
	series = {ESEC/FSE 2013}
}

@ARTICLE{liu2018mining,
	author={Liu, Kui and Kim, Dongsun and Bissyandé, Tegawendé F. and Yoo, Shin and Le Traon, Yves},
	journal={IEEE Transactions on Software Engineering}, 
	title={Mining Fix Patterns for FindBugs Violations}, 
	year={2021},
	volume={47},
	number={1},
	pages={165-188},
	doi={10.1109/TSE.2018.2884955}}

@inproceedings{humbatova2020taxonomy,
	author = {Humbatova, Nargiz and Jahangirova, Gunel and Bavota, Gabriele and Riccio, Vincenzo and Stocco, Andrea and Tonella, Paolo},
	title = {Taxonomy of real faults in deep learning systems},
	year = {2020},
	isbn = {9781450371216},
	publisher = {Association for Computing Machinery},
	address = {New York, NY, USA},
	url = {https://doi.org/10.1145/3377811.3380395},
	doi = {10.1145/3377811.3380395},
	booktitle = {Proceedings of the ACM/IEEE 42nd International Conference on Software Engineering},
	pages = {1110–1121},
	numpages = {12},
	location = {Seoul, South Korea},
	series = {ICSE '20}
}

@inproceedings{liu2019tbar,
	author = {Liu, Kui and Koyuncu, Anil and Kim, Dongsun and Bissyand\'{e}, Tegawend\'{e} F.},
	title = {TBar: revisiting template-based automated program repair},
	year = {2019},
	isbn = {9781450362245},
	publisher = {Association for Computing Machinery},
	address = {New York, NY, USA},
	url = {https://doi.org/10.1145/3293882.3330577},
	doi = {10.1145/3293882.3330577},
	booktitle = {Proceedings of the 28th ACM SIGSOFT International Symposium on Software Testing and Analysis},
	pages = {31–42},
	numpages = {12},
	location = {Beijing, China},
	series = {ISSTA 2019}
}

@inproceedings{wTest,
	author = {Hu, Jiajun and Wei, Lili and Liu, Yepang and Cheung, Shing-Chi},
	title = {$\omega$Test: WebView-Oriented Testing for Android Applications},
	year = {2023},
	isbn = {9798400702211},
	publisher = {Association for Computing Machinery},
	address = {New York, NY, USA},
	url = {https://doi.org/10.1145/3597926.3598112},
	doi = {10.1145/3597926.3598112},
	pages = {992–1004},
	numpages = {13},
	location = {Seattle, WA, USA},
	series = {ISSTA 2023}
}

@inproceedings{hybridroid,
	author = {Lee, Sungho and Dolby, Julian and Ryu, Sukyoung},
	title = {HybriDroid: static analysis framework for Android hybrid applications},
	year = {2016},
	isbn = {9781450338455},
	publisher = {Association for Computing Machinery},
	address = {New York, NY, USA},
	url = {https://doi.org/10.1145/2970276.2970368},
	doi = {10.1145/2970276.2970368},
	booktitle = {Proceedings of the 31st IEEE/ACM International Conference on Automated Software Engineering},
	pages = {250–261},
	numpages = {12},
	location = {Singapore, Singapore},
	series = {ASE '16}
}

@article{koyuncu2020fixminer,
	title = {{FixMiner}: {Mining} relevant fix patterns for automated program repair},
	volume = {25},
	issn = {1573-7616},
	url = {https://doi.org/10.1007/s10664-019-09780-z},
	doi = {10.1007/s10664-019-09780-z},
	number = {3},
	journal = {Empirical Software Engineering},
	author = {Koyuncu, Anil and Liu, Kui and Bissyandé, Tegawendé F. and Kim, Dongsun and Klein, Jacques and Monperrus, Martin and Le Traon, Yves},
	month = may,
	year = {2020},
	pages = {1980--2024},
}

@ARTICLE{bavota2015impact,
	author={Bavota, Gabriele and Linares-Vásquez, Mario and Bernal-Cárdenas, Carlos Eduardo and Penta, Massimiliano Di and Oliveto, Rocco and Poshyvanyk, Denys},
	journal={IEEE Transactions on Software Engineering}, 
	title={The Impact of API Change- and Fault-Proneness on the User Ratings of Android Apps}, 
	year={2015},
	volume={41},
	number={4},
	pages={384-407},
	doi={10.1109/TSE.2014.2367027}}

@ARTICLE{papageorgiou2018security,
	author={Papageorgiou, Achilleas and Strigkos, Michael and Politou, Eugenia and Alepis, Efthimios and Solanas, Agusti and Patsakis, Constantinos},
	journal={IEEE Access}, 
	title={Security and Privacy Analysis of Mobile Health Applications: The Alarming State of Practice}, 
	year={2018},
	volume={6},
	number={},
	pages={9390-9403},
	doi={10.1109/ACCESS.2018.2799522}}

@article{senanayake2022android,
	author = {Senanayake, Janaka and Kalutarage, Harsha and Al-Kadri, Mhd Omar and Petrovski, Andrei and Piras, Luca},
	title = {Android Source Code Vulnerability Detection: A Systematic Literature Review},
	year = {2023},
	issue_date = {September 2023},
	publisher = {Association for Computing Machinery},
	address = {New York, NY, USA},
	volume = {55},
	number = {9},
	issn = {0360-0300},
	url = {https://doi.org/10.1145/3556974},
	doi = {10.1145/3556974},
	journal = {ACM Comput. Surv.},
	month = jan,
	articleno = {187},
	numpages = {37}
}

@article{biornhansen2020empirical,
	title = {An empirical investigation of performance overhead in cross-platform mobile development frameworks},
	volume = {25},
	issn = {1573-7616},
	url = {https://doi.org/10.1007/s10664-020-09827-6},
	doi = {10.1007/s10664-020-09827-6},
	number = {4},
	journal = {Empirical Software Engineering},
	author = {Biørn-Hansen, Andreas and Rieger, Christoph and Grønli, Tor-Morten and Majchrzak, Tim A. and Ghinea, Gheorghita},
	month = jul,
	year = {2020},
	pages = {2997--3040},
}

@INPROCEEDINGS{malavolta2015hybrid,
	author={Malavolta, Ivano and Ruberto, Stefano and Soru, Tommaso and Terragni, Valerio},
	booktitle={2015 2nd ACM International Conference on Mobile Software Engineering and Systems}, 
	title={Hybrid Mobile Apps in the Google Play Store: An Exploratory Investigation}, 
	year={2015},
	volume={},
	number={},
	pages={56-59},
	doi={10.1109/MobileSoft.2015.15}}

@inproceedings {possemato2020https,
	author = {Andrea Possemato and Yanick Fratantonio},
	title = {Towards {HTTPS} Everywhere on Android: We Are Not There Yet},
	booktitle = {29th USENIX Security Symposium (USENIX Security 20)},
	year = {2020},
	isbn = {978-1-939133-17-5},
	pages = {343--360},
	url = {https://www.usenix.org/conference/usenixsecurity20/presentation/possemato},
	publisher = {USENIX Association},
	month = aug
}

@inproceedings{fahl2013rethinking,
	author = {Fahl, Sascha and Harbach, Marian and Perl, Henning and Koetter, Markus and Smith, Matthew},
	title = {Rethinking SSL development in an appified world},
	year = {2013},
	isbn = {9781450324779},
	publisher = {Association for Computing Machinery},
	address = {New York, NY, USA},
	url = {https://doi.org/10.1145/2508859.2516655},
	doi = {10.1145/2508859.2516655},
	booktitle = {Proceedings of the 2013 ACM SIGSAC Conference on Computer \& Communications Security},
	pages = {49–60},
	numpages = {12},
	location = {Berlin, Germany},
	series = {CCS '13}
}

@article{liu2018ssl,
	title = {An automatically vetting mechanism for {SSL} error-handling vulnerability in android hybrid {Web} apps},
	volume = {21},
	issn = {1573-1413},
	url = {https://doi.org/10.1007/s11280-017-0458-9},
	doi = {10.1007/s11280-017-0458-9},
	number = {1},
	journal = {World Wide Web},
	author = {Liu, Yang and Zuo, Chaoshun and Zhang, Zonghua and Guo, Shanqing and Xu, Xinshun},
	month = jan,
	year = {2018},
	pages = {127--150},
}

@InProceedings{heitkotter2013framework,
	author="Heitk{\"o}tter, Henning
	and Hanschke, Sebastian
	and Majchrzak, Tim A.",
	editor="Cordeiro, Jos{\'e}
	and Krempels, Karl-Heinz",
	title="Evaluating Cross-Platform Development Approaches for Mobile Applications",
	booktitle="Web Information Systems and Technologies",
	year="2013",
	publisher="Springer Berlin Heidelberg",
	address="Berlin, Heidelberg",
	pages="120--138",
	isbn="978-3-642-36608-6"
}

@misc{F-Droid,
	author       = {{F-Droid Contributors}},
	title        = {{F-Droid}: Free and open source {Android} app repository},
	howpublished = {\url{https://f-droid.org}},
	year         = {2026},
	note         = {Accessed: 2026-03-03}
}

@misc{cwe,
	author       = {{MITRE}},
	title        = {{Common Weakness Enumeration (CWE)}},
	howpublished = {\url{https://cwe.mitre.org/}},
	year         = {2026},
	note         = {Accessed: 2026-06-02}
}

@misc{androiddevs_webview,
	author       = {{Android Developers}},
	title        = {Build web apps in {WebView}},
	howpublished = {\url{https://developer.android.com/develop/ui/views/layout/webapps/webview}},
	organization = {Google},
	year         = {2026},
	month        = may,
	note         = {Last updated 2026-05-01. Accessed: 2026-06-01}
}

@misc{androidWebViewApi,
	author       = {{Android Developers}},
	title        = {{WebView}: API Reference},
	howpublished = {\url{https://developer.android.com/reference/android/webkit/WebView}},
	organization = {Google},
	note         = {Accessed: 2026-11-06}
}

@misc{androidNativeBridgeRisks,
	author       = {AndroidDevelopers},
	title        = {Insecure {WebView} native bridges},
	howpublished = {\url{https://developer.android.com/privacy-and-security/risks/insecure-webview-native-bridges}},
	organization = {Google},
	note         = {Accessed: 2026-06-02}
}

@misc{androidDocs,
	author       = {{Android Developers}},
	title        = {Android Developer Documentation},
	howpublished = {\url{https://developer.android.com}},
	organization = {Google},
	note         = {Includes: WebSettings, WebView, SslErrorHandler, GeolocationPermissions,
	WebChromeClient, WebView native bridges, and cleartext communications
	references. Accessed: 2026-06-02}
}

\end{document}